\documentclass[aps,prx,reprint,superscriptaddress,twocolumn,longbibliography,floatfix]{revtex4-2}
\usepackage{amsfonts,amssymb,amscd,amsthm}
\usepackage{graphicx}
\usepackage{mathrsfs}
\usepackage[intlimits]{amsmath}
\usepackage[stretch=27]{microtype}
\usepackage[colorlinks, citecolor=red]{hyperref}

\theoremstyle{definition}
\newtheorem*{theorem*}{Theorem}

\begin{document}
\title{High-Performance Neural Decoding with\texorpdfstring{\\}{}
Fault-Configuration Estimates and Crosstalk-Aware Training}

\author{Gao-Xiang Tang}
\affiliation{Center for Quantum Information, Institute for Interdisciplinary Information Sciences, Tsinghua University, Beijing 100084, PR China}
\affiliation{Hefei National Laboratory, Hefei 230088, PR China}

\author{Wen-Ding Zhao}
\email[Corresponding author: ]{7420260004@bit.edu.cn}
\affiliation{School of Interdisciplinary Science, Beijing Institute of Technology, 100081 Beijing, China}
\affiliation{Beijing Key Laboratory of Quantum Matter State Control and Ultra-Precision Measurement Technology, 100081 Beijing, China}
\affiliation{Huayi Boao (Beijing) Quantum Technology Co., Ltd., 100176 Beijing, China}
\affiliation{Huayi Boao (Hunan) Quantum Technology Co., Ltd., 410000 Hunan, China}

\begin{abstract}
Fault-tolerant quantum computing requires fast and accurate decoders, and machine learning (ML) offers a competitive approach. Many high-performance ML decoders are trained to predict only final logical flips, which do not provide the intermediate corrections needed for non-Clifford feedforward. We propose an ML decoder based on message passing that returns an estimated fault configuration and achieves lower logical error rates in memory experiments and more accurate feedforward information in lattice surgery than Tesseract and RelayBP. Furthermore, our model can be trained for specific noise models. Under a noise model with many crosstalk channels, training the decoder at the expected crosstalk strength lowers the logical error rate without enlarging the decoding graph.
\end{abstract}

\maketitle

\raggedbottom
\section{Introduction}

Quantum computers promise to solve problems beyond the reach of classical computation, but realizing this potential requires overcoming the fragility of quantum information~\cite{shor1997}. Errors in physical operations accumulate as computations become longer, limiting the depth and reliability of quantum algorithms. Quantum error correction (QEC) addresses this challenge by encoding information redundantly across physical qubits, allowing errors to be detected and corrected while preserving the logical state~\cite{shor1995,steane1996}. Turning this principle into useful fault-tolerant computation requires sufficiently low logical error rates at an affordable physical-qubit cost. Recent advances in quantum low-density parity-check (qLDPC) codes offer promising routes to reducing this overhead, while improved architectures and circuit designs have substantially lowered the projected qubit requirements for practical algorithms~\cite{panteleev2022,bravyi2024,cain2026}. Alongside these theoretical developments, QEC and logical operations have been demonstrated in trapped-ion systems~\cite{paetznick2024,berthusen2026}, neutral-atom arrays~\cite{bluvstein2026,atom2026toric}, and superconducting processors~\cite{google2025colour,wang2026}.

Decoding is a central component of QEC, translating noisy syndrome measurements into correction decisions. Conventional approaches include minimum-weight perfect matching, belief-propagation (BP) methods such as BP+OSD and RelayBP, and search-based decoders such as Tesseract~\cite{higgott2025,roffe2020,muller2025,beni2025}. As QEC progresses from offline analysis of quantum memory experiments toward online decoding, the need for high throughput and low latency has motivated machine-learning (ML) decoders that exploit GPU parallelism~\cite{caldwell2025}. Within this landscape, neural BP improves decoding by introducing trainable weights while retaining the message-passing structure of BP~\cite{liu2019}. Astra learns message-passing updates using graph neural networks and outperforms BP+OSD on bivariate bicycle (BB) codes in its reported benchmarks~\cite{maan2025}. Convolutional and graph-based neural architectures have demonstrated accurate recovery of final logical observables in quantum memory experiments with fast GPU inference~\cite{gu2026,chamberland2026}. Recurrent transformer architectures learn spatial and temporal correlations in syndrome histories and achieve high decoding accuracy on experimental data from Google's superconducting processors~\cite{bausch2024,alphaqubit2}. Attention-based neural decoders have also been applied to neutral-atom experiments, accounting for gate-induced error correlations and atom loss in logical circuits~\cite{bonillaataides2026,bluvstein2026}.

\begin{figure*}[t]
\centering
\includegraphics[width=\textwidth]{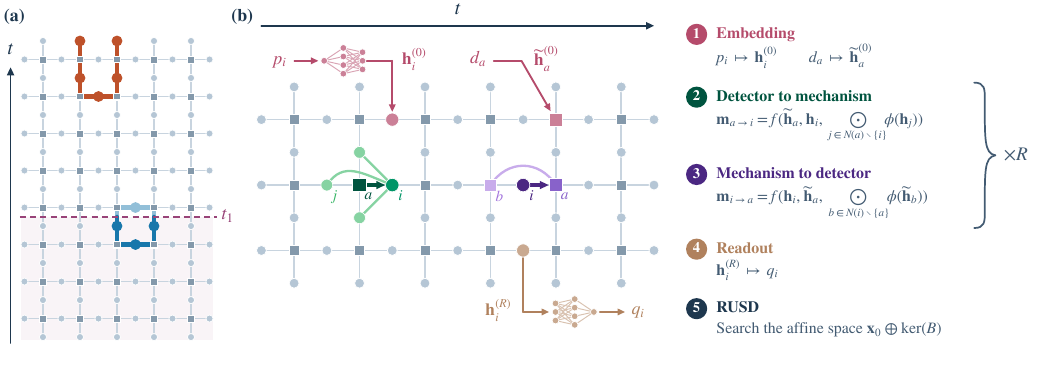}
\caption{\label{fig:decoder-schematic}Motivation and schematic of the FP+RUSD decoder. (a) Limitations of predicting only final logical flips. In the spacetime Tanner graph, time increases upward along the arrow labeled $t$. Circles denote fault mechanisms and squares denote detectors. Many ML decoders are trained to predict final logical flips. To this end, they are given either syndrome information derived from destructive measurements of the data qubits~\cite{bausch2024,alphaqubit2,bonillaataides2026,jin2026rapids} or a perfectly measured syndrome~\cite{gu2026}, effectively closing the temporal boundary at the final layer of the graph. Without the final measurement of a quantum memory experiment, the orange timelike chain ends at the open temporal boundary, leaving the logical class unprotected by the code distance. Predicting logical flips at earlier rounds does not help because truncating the logically trivial blue loop at the dashed line likewise leaves the logical class at the earlier round $t_1$ unprotected. (b) Schematic of the FP+RUSD decoder operating on a spacetime Tanner graph. The decoder proceeds in five steps. (1) Embed the prior probabilities $p_i$ and detector values $d_a$ into feature vectors $\mathbf{h}_i^{(0)}$ and $\widetilde{\mathbf{h}}_a^{(0)}$, respectively. (2) Pass messages from detectors to mechanisms along every edge of the Tanner graph. (3) Pass messages from mechanisms to detectors along every edge. Perform steps 2 and 3 synchronously for $R$ iterations. (4) Read out the marginal posterior fault probabilities $q_i$ from the mechanism features $\mathbf{h}_i^{(R)}$. (5) Use $\mathbf{q}$ to guide the search over the affine space $\mathbf{x}_0\oplus\ker B$ of configurations satisfying $B\mathbf{x}=\mathbf{d}$ and return the lowest-cost configuration found.}
\end{figure*}

Fault-tolerant computation places additional demands on decoders beyond quantum memory. Feedforward and online decoding require intermediate corrections inferred from the available syndrome history~\cite{cain2026,bhardwaj2026,skoric2023}. Figure~\ref{fig:decoder-schematic}(a) illustrates why predicting only final logical flips, as done by several existing neural decoders~\cite{gu2026,bausch2024,alphaqubit2,bonillaataides2026,jin2026rapids}, cannot provide this information. This motivates an ML decoder that returns an estimated fault configuration while achieving state-of-the-art decoding accuracy and low latency.

In this work, we propose the feature-passing (FP) neural decoder shown in Fig.~\ref{fig:decoder-schematic}(b). It extends BP-style local inference to learned vector representations, building on neural message-passing architectures~\cite{kschischang2001,gilmer2017,maan2025}. FP shares parameters across nodes and edges of the same type and across iterations, excludes the recipient from each neighborhood aggregation, and exploits the parity structure over $\mathbb{F}_2$. The network is trained with binary cross-entropy (BCE) loss on sampled fault configurations represented on a phenomenological graph. It estimates marginal posterior fault probabilities, whose independent hard decisions need not satisfy the detector constraints. We therefore introduce randomized unconstrained statistics decoding (RUSD), a post-processing method based on the affine-space formulation of best-first ordered statistics decoding~\cite{banfi2026}, reducing both latency and logical error rates.

Together, FP and RUSD achieve lower logical error rates (LERs) than RelayBP and Tesseract on Gross codes of different sizes. The geometric mean single-shot latency of FP+RUSD is below $1$~ms per cycle for Gross codes with up to $576$ data qubits and is comparable to the QEC cycle times of some trapped-ion and neutral-atom systems~\cite{ryananderson2021,bluvstein2026}. For $T$-gate injection by lattice surgery~\cite{yoder2025tour}, FP+RUSD also achieves a lower feedforward error probability than both baselines. In trapped-ion systems, parallel entangling gates couple to shared phonon modes, introducing crosstalk between different gate pairs~\cite{figgatt2019,lu2019,liu2025crosstalk}. Although frequency multiplexing can suppress these errors, the number of possible crosstalk channels grows quadratically with the number of gates executed in parallel, posing a substantial challenge for circuit-level decoding~\cite{tang2026parallel,liu2025crosstalk}. For the $[[296,78,12]]$ pair-partition code (PP296)~\cite{okada2026}, we train FP on circuit-level samples while decoding on a smaller graph containing only data and measurement errors. Matching the training noise to the crosstalk strength reduces the LER without enlarging the decoding graph.

\section{Background and motivation}
\label{sec:background}

\subsection{Decoding on a spacetime Tanner graph}

A stabilizer code encodes logical qubits in data qubits and uses ancilla qubits to measure stabilizers. Repeated syndrome-extraction rounds help distinguish data errors from measurement errors. Let $s_{c,t}$ denote the measured syndrome bit for stabilizer $c$ in round $t$. The detector value $d_{c,t}=s_{c,t}\oplus s_{c,t-1}$ records the change between consecutive outcomes. We collect all detector values in the decoding window into $\mathbf{d}$, with $d_a=d_{c,t}$ for $a=(c,t)$. The unindexed scalar $d$ denotes the code distance.

In a stochastic Pauli noise model, obtained by Pauli twirling when needed, a fault mechanism is a Pauli error on one or more qubits at a given circuit location. The binary variable $x_i$ indicates whether mechanism $i$ occurs, so $\mathbf{x}$ specifies the fault configuration and $\mathbf{p}$ gives the corresponding prior probabilities. The binary vector $\boldsymbol{\ell}$ records logical-observable flips, with $\ell_\alpha=1$ when observable $\alpha$ is flipped. Here, $\alpha$ labels a logical qubit and its $X$ or $Z$ observable.

Binary matrices $B$ and $A$ map a fault configuration to its detector values and logical-observable flips, respectively~\cite{gidney2021stim}. Over $\mathbb{F}_2$,
\begin{equation}
B\mathbf{x}=\mathbf{d},\qquad \boldsymbol{\ell}=A\mathbf{x}.
\label{eq:decoding}
\end{equation}
The matrix $B$ defines the spacetime Tanner graph, a bipartite graph whose nodes represent fault mechanisms and detectors. An edge connects mechanism $i$ to detector $a$ when $B_{ai}=1$. Given $\mathbf{p}$, $\mathbf{d}$, and $B$, a fault-configuration decoder seeks an estimate $\hat{\mathbf{x}}$ satisfying the detector constraints, $B\hat{\mathbf{x}}=\mathbf{d}$. Decoding succeeds if the estimate also has the correct logical effect, $A\hat{\mathbf{x}}=\boldsymbol{\ell}$. A logical-flip decoder directly predicts $\hat{\boldsymbol{\ell}}$ without reconstructing a fault configuration.

This formulation accommodates both circuit-level and phenomenological noise. At the circuit level, mechanisms describe faults in physical operations, such as $Z$ errors from idle dephasing or $XX$ errors from imperfect two-qubit gates. A phenomenological model instead describes data errors between rounds and flips of measured syndrome bits~\cite{dennis2002}. Their effective prior probabilities can be derived by propagating physical Pauli faults through the Clifford syndrome-extraction circuit. Let $\mathbf{e}_t$ encode the $X$ and $Z$ components of newly introduced data errors in round $t$, and let $\mathbf{m}_t$ denote the measurement errors in that round. The detector vector then satisfies
\begin{equation}
\mathbf{d}_t=H\mathbf{e}_t\oplus\mathbf{m}_t\oplus\mathbf{m}_{t-1},
\end{equation}
where $H$ is the binary parity-check matrix mapping data-error configurations to stabilizer syndromes. Each column represents an $X$ or $Z$ error on a data qubit, with $H_{ci}=1$ when that error anticommutes with stabilizer $c$. For Calderbank--Shor--Steane (CSS) codes, $H$ can be arranged in block-diagonal form, allowing the parity constraints for $X$ and $Z$ errors to be treated separately. In this work, we first benchmark our decoder under phenomenological noise on Gross codes of varying sizes~\cite{bravyi2024}, then evaluate its ability to learn circuit-level noise models containing crosstalk channels.

\flushbottom
\subsection{Motivation for fault-configuration decoding}

In a quantum memory experiment, predicting the final logical flips $\boldsymbol{\ell}$ in Eq.~\eqref{eq:decoding} is sufficient to determine the logical outcome. However, fault-tolerant quantum computation often requires correction information at intermediate stages that a decoder trained to predict only final logical flips cannot provide [Fig.~\ref{fig:decoder-schematic}(a)].
Two important examples are feedforward in the implementation of non-Clifford gates and online decoding of a continuous syndrome stream. In both cases, the decoder must infer corrections for a specified part of the circuit using syndrome information from a larger spacetime region. In particular, reliable inference of earlier measurement outcomes can require subsequent syndrome-extraction rounds to suppress the effects of measurement errors~\cite{cain2026,bhardwaj2026}.

In measurement-based implementations of universal fault-tolerant quantum computation, non-Clifford operations commonly require feedforward. For example, teleporting a $T$ gate using a magic state requires a conditional $S$ correction determined by a logical measurement outcome~\cite{bravyi2005,skoric2023}. In code switching, stabilizer measurements determine the Pauli corrections required to enter the target code space before applying transversal non-Clifford gates~\cite{anderson2014}. In magic-state cultivation, newly introduced stabilizers with random measurement outcomes must be brought into the desired eigenspaces before the next layer of $T$ gates~\cite{gidney2024}. These operations therefore require knowledge of the corrected measurement outcomes or the Pauli frame at specific stages of the computation.

Online decoding imposes a related requirement. In sliding-window and parallel-window decoding, the decoder processes a spacetime window containing a commit region and a surrounding buffer~\cite{skoric2023,tan2023}. Syndrome information from the entire window contributes to decoding, while only corrections within the commit region are finalized. When a correction chain crosses the boundary of this region, committing only part of the chain introduces additional detection events that must be accounted for in subsequent decoding windows~\cite{skoric2023}. Updating the remaining detector record therefore requires knowledge of the spatial and temporal support of the committed corrections.

Among high-performance ML decoders developed for quantum memory experiments~\cite{gu2026,bausch2024,alphaqubit2,chamberland2026}, many predict only the final logical flips. These predictions do not resolve how faults contribute to the logical state at intermediate stages or how corrections are distributed across the decoding window.
Alternatively, one could train a decoder to predict selected stabilizer outcomes at a specified round~\cite{bonillaataides2026}, but this approach limits flexibility. For codes encoding multiple logical qubits, a decoder trained on the stabilizers used to measure one logical qubit may not generalize to measurements of another. Generalization to more complex non-Clifford operations may be even more challenging.
An estimated fault configuration $\hat{\mathbf{x}}$ retains the spatial and temporal information needed to correct stabilizer measurement outcomes at a specified round, as required for fault-tolerant measurements, or to infer corrections within a commit region. This flexibility motivates our choice of fault-configuration decoding.

\section{Decoder design}
\label{sec:decoder-design}

The FP network in Fig.~\ref{fig:decoder-schematic}(b) can be viewed as a vector-valued generalization of BP, in which hidden states replace scalar log-likelihood ratios and learnable neural components extend the message updates. Building on the message-passing neural network framework~\cite{gilmer2017}, we organize the architecture around three design principles.
\begin{enumerate}
\setlength{\itemsep}{2pt}
\item The mechanism--detector graph determines connectivity. Parameters are shared across nodes or edges of the same type and across iterations.
\item As in BP, the sender excludes the recipient from the neighborhood aggregation when passing features in either direction.
\item Detector encoding and feature passing exploit the parity structure over $\mathbb{F}_2$.
\end{enumerate}

The first principle allows a single trained model to be applied to any error-correcting code without retraining. Fine-tuning for a specific noise model or code topology can further improve decoding performance.

Independent hard decisions based on the estimated marginal posterior probabilities of individual fault mechanisms do not guarantee that the resulting fault configuration is consistent with all syndrome measurement outcomes. We therefore use randomized unconstrained statistics decoding (RUSD) for post-processing. RUSD performs a randomized search over the affine space $\mathbf{x}_0\oplus\ker B$, where $\mathbf{x}_0$ is a particular solution of $B\mathbf{x}=\mathbf{d}$ obtained by ordered statistics decoding of order zero (OSD-0)~\cite{roffe2020}. RUSD is a refinement of best-first ordered statistics decoding (BF-OSD)~\cite{banfi2026}.

\subsection{Initialization and detector encoding}

FP operates on the full spacetime Tanner graph defined by $B$ in Eq.~\eqref{eq:decoding}. For training and validation, we follow $T$ noisy syndrome-extraction rounds with an ideal measurement, giving $T+1$ detector layers. The final layer helps distinguish late measurement errors from data errors that could lead to a logical failure. This reduces boundary effects when estimating the bulk BCE and logical error rate per cycle.

Each node $v$ stores a hidden state $\mathbf{h}_v^{(r)}\in\mathbb{R}^D$ of dimension $D$. Here $r$ counts the completed FP iterations, from initialization at $r=0$ to the final readout at $r=R$, whereas $t$ labels physical syndrome-extraction rounds. The node type $\tau_v$ distinguishes data-error mechanisms, measurement-error mechanisms, and detectors. Only the node states persist between iterations. The network recomputes all edge messages at each iteration. Appendix~\ref{app:fp} specifies the architecture of each learned function.

For mechanism $i$ with prior fault probability $p_i$, a learned embedding $E_{\tau_i}$ maps the prior log-likelihood ratio $\lambda_i$ to the initial state,
\begin{equation}
\lambda_i=\log\frac{1-p_i}{p_i},\qquad
\mathbf{h}_i^{(0)}=E_{\tau_i}(\lambda_i).
\label{eq:fp-prior}
\end{equation}
The priors enter the network only at initialization. All detectors start from the same trainable nonzero vector $\mathbf{h}_a^{(0)}=\mathbf{c}_{\mathrm{det}}$, independent of the observations.

Each time the network reads the state of detector $a$, it applies a sign determined by $d_a$. The learned functions receive the resulting states $\widetilde{\mathbf{h}}_v^{(r)}$, given by
\begin{equation}
\widetilde{\mathbf{h}}_a^{(r)}=(-1)^{d_a}\mathbf{h}_a^{(r)},\qquad
\widetilde{\mathbf{h}}_i^{(r)}=\mathbf{h}_i^{(r)}.
\end{equation}
The sign change leaves the stored state intact. It encodes the two possible parities as opposite signs, so that addition modulo two corresponds to multiplication.

\subsection{Feature passing}

Consider the message from detector $a$ to mechanism $i$. If $d_a=1$, then $x_i=1$ precisely when an even number of the other mechanisms adjacent to $a$ have occurred. For $d_a=0$, the required parity is odd. The BP check update captures this dependence through a product over the other neighbors~\cite{liu2019}. FP generalizes this operation to a product of learned feature vectors.

Let $N(v)$ denote the neighbors of node $v$. For each directed edge $v\to u$, the network uses neighborhood aggregation~\cite{gilmer2017,hamilton2017} to form a summary that excludes the recipient $u$,
\begin{equation}
\mathbf{C}_{v\setminus u}^{(r)}=\bigodot_{w\in N(v)\setminus\{u\}}
\phi_{\tau_w\to\tau_v}\!\left(\widetilde{\mathbf{h}}_w^{(r)}\right).
\label{eq:fp-product}
\end{equation}
The learned map $\phi_{\tau_w\to\tau_v}$ depends on the directed edge type and transforms the state of $w$ into a vector of $K$ features. The elementwise product $\bigodot$ is invariant under permutations of the neighbors and equals the all-ones vector in $\mathbb{R}^K$ when the set is empty.

The message function $f_{\tau_v\to\tau_u}$ combines the two endpoint states with the neighbor summary to produce a message of dimension $D_{\mathrm{msg}}$,
\begin{equation}
\mathbf{m}_{v\to u}^{(r)}=f_{\tau_v\to\tau_u}\!\left(
\widetilde{\mathbf{h}}_v^{(r)},\widetilde{\mathbf{h}}_u^{(r)},
\mathbf{C}_{v\setminus u}^{(r)}\right).
\end{equation}
Thus the recipient $u$ is excluded from the product in Eq.~\eqref{eq:fp-product} while its state remains available to $f$. The stored states can also retain information from earlier exchanges along the same edge.

Each node $v$ sums its incoming messages to obtain $\mathbf{g}_v^{(r)}$. A learned function $U_{\tau_v}$ then determines the increment to the stored state,
\begin{align}
\mathbf{g}_v^{(r)}&=\sum_{u\in N(v)}\mathbf{m}_{u\to v}^{(r)},\\
\mathbf{h}_v^{(r+1)}&=\mathbf{h}_v^{(r)}+U_{\tau_v}\!\left(\widetilde{\mathbf{h}}_v^{(r)},\mathbf{g}_v^{(r)}\right).
\end{align}
All nodes are updated synchronously using messages computed from the states at iteration $r$. The summary $\mathbf{C}_{v\setminus u}^{(r)}$ allows information to travel up to two edges per iteration. Thus, two mechanisms (detectors) can exchange information in a single iteration if they share a detector (mechanism). The number of iterations $R$ is chosen to be comparable to the code distance $d$.

\subsection{Readout and training objective}

For each mechanism $i$, a learned readout $\rho_{\tau_i}$ maps the hidden state to a scalar logit. Applying the logistic sigmoid $\sigma$ gives the estimated fault probability
\begin{equation}
q_i^{(r)}=\sigma\!\left(\rho_{\tau_i}(\mathbf{h}_i^{(r)})\right).
\end{equation}
The readout is shared across all supervised iterations.

FP is trained with one label $x_i$ per fault mechanism. For each sampled configuration $\mathbf{x}$, the network receives $B$, $\mathbf{p}$, and the resulting detector record $\mathbf{d}$. Let $\mathcal{M}$ be the set of all data-error and measurement-error mechanisms in the window. Averaging the binary cross-entropy (BCE)~\cite{bishop2006} over these mechanisms gives the loss for this sample at iteration $r$,
\begin{equation}
\begin{aligned}
\mathcal{L}_{\mathrm{BCE}}^{(r)}=-\frac{1}{|\mathcal{M}|}\sum_{i\in\mathcal{M}}
\bigl[&x_i\log q_i^{(r)}\\
&{}+(1-x_i)\log(1-q_i^{(r)})\bigr].
\end{aligned}
\label{eq:fp-bce}
\end{equation}
Only mechanism nodes receive direct supervision. To facilitate training, the loss is evaluated at two intermediate iterations and at the final iteration~\cite{liu2019}. Backpropagation spans all $R$ iterations, with the final iteration carrying most of the weight in the combined loss.

A soft penalty for violated parity checks~\cite{liu2019,maan2025} cannot guarantee that the thresholded predictions satisfy all detector constraints. We omit this penalty and enforce the constraints during post-processing.

Many fault configurations can give rise to the same detector record. Consequently, even for fixed network inputs $\mathbf{d}$, $\mathbf{p}$, and $B$, the training labels $\mathbf{x}$ can vary across samples. Averaging Eq.~\eqref{eq:fp-bce} over these configurations replaces each binary label $x_i$ by its conditional mean $\Pr(x_i=1\mid\mathbf{d},\mathbf{p},B)$. The resulting expected loss is minimized when each prediction $q_i^{(r)}$ equals the corresponding marginal posterior probability, even when different fault mechanisms are correlated.

\subsection{Post-processing based on RUSD}
\label{sec:rusd}

Given the prior fault probabilities $\mathbf{p}$, the detector record $\mathbf{d}$, and the estimated marginal posterior probabilities $\mathbf{q}$, RUSD seeks a fault configuration $\hat{\mathbf{x}}$ that solves
\begin{equation}
\min_{\mathbf{x}:\,B\mathbf{x}=\mathbf{d}} C(\mathbf{x}),
\qquad C(\mathbf{x})=\sum_{i\in\mathcal{M}}x_i\log\frac{1-p_i}{p_i}.
\label{eq:rusd-cost}
\end{equation}
The priors determine the cost, while the posterior estimates from BP or a neural network guide the search. Here we use the final FP readout, $q_i=q_i^{(R)}$.

The priors $p_i$ are typically small, whereas the posterior estimates $q_i$ often cluster near zero or one. For example, on Gross576 at a physical error rate of $p=2.5\%$, FP achieves a mean BCE of $0.00348$ and assigns an average probability of $0.170\%$ to the incorrect label across all mechanisms and samples. Even so, independent hard decisions can violate the detector constraints.

RUSD first thresholds each $q_i$ at $1/2$ and returns the resulting configuration immediately if it satisfies $B\mathbf{x}=\mathbf{d}$. Otherwise, it uses ordered statistics decoding of order zero (OSD-0)~\cite{roffe2020} to find a particular solution $\mathbf{x}_0$. 

All configurations satisfying the detector constraints then take the form~\cite{banfi2026}
\begin{equation}
\mathbf{x}=\mathbf{x}_0\oplus G\mathbf{z},
\label{eq:rusd-affine}
\end{equation}
where the columns of $G$ form a basis of $\ker B$. Each bit of the binary vector $\mathbf{z}$ indicates whether to flip a free variable relative to $\mathbf{x}_0$, and the corresponding column of $G$ specifies which mechanisms flip together to preserve the detector record.

Starting from $\mathbf{x}_0$, RUSD performs unconstrained greedy coordinate descent over $\mathbf{z}$, flipping at each step the bit that gives the largest decrease in $C$. The descent stops when no single flip lowers the cost or the step limit is reached.

A configuration that is locally optimal in one basis may admit a single flip that lowers the cost in another. To explore different bases, RUSD adds independent zero-mean Gaussian noise to the original reliabilities before each subsequent trial, then repeats OSD-0 and greedy descent with the resulting column ordering. The search stops after $64$ trials or earlier if, at any of the checkpoints $16,24,32,\ldots$, the best cost has remained unchanged over the last eight trials and the candidate configurations from all trials so far predict the same logical-observable flips. In either case, RUSD returns the lowest-cost configuration found.

\section{Numerical results}
\label{sec:numerical}

We first compare FP+RUSD with RelayBP~\cite{muller2025} and Tesseract~\cite{beni2025} in quantum memory experiments on a family of Gross codes~\cite{bravyi2024,symons2026} under uniform phenomenological noise. Under the same noise model, the lattice surgery benchmark tests how accurately the three decoders recover the feedforward bit for $T$-gate injection~\cite{yoder2025tour}. Finally, we use PP296 to show that training FP on circuit-level samples with crosstalk lowers the LER even when the decoding graph includes only data and measurement errors.

\subsection{Gross codes under phenomenological noise}
\label{sec:gross}

\begin{figure*}[t]
\centering
\includegraphics[width=\textwidth]{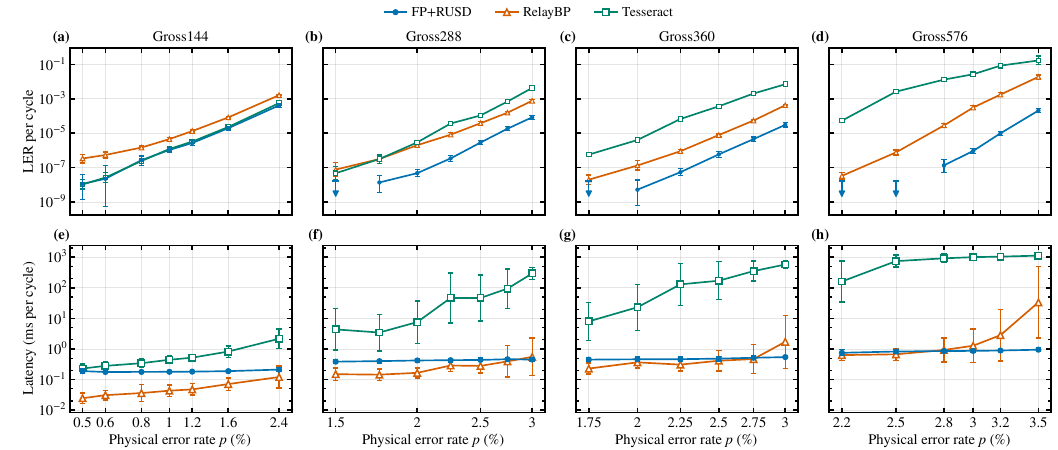}
\caption{\label{fig:gross}Decoding accuracy and latency for four Gross codes. Each data qubit undergoes an $X$ error with probability $p$ per cycle, and each check outcome flips with the same probability per noisy round. (a)--(d) Block LER per cycle, $1-(1-P_{\mathrm{block}})^{1/21}$, where $P_{\mathrm{block}}$ is the probability of a block failure over the full window, estimated by direct Monte Carlo sampling. Error bars show $95\%$ confidence intervals. Downward arrows indicate $95\%$ upper bounds for points with no observed failures. (e)--(h) Single-shot latency per cycle. FP+RUSD runs on a single GPU, while RelayBP and Tesseract each run on a single CPU core. Symbols show geometric means over $50$ shots for each decoder. Error bars extend one sample standard deviation above and below the mean on a logarithmic scale.}
\end{figure*}

The four Gross codes each encode $12$ logical qubits. Their names, Gross144, Gross288, Gross360, and Gross576, indicate their respective numbers of data qubits. Appendix~\ref{app:gross} gives the code constructions.
Each memory experiment consists of $T=20$ noisy rounds of $Z$-check measurements followed by an ideal final measurement. Before each of the $21$ rounds, each data qubit independently undergoes an $X$ error with probability $p$. In the noisy rounds, each check outcome also flips independently with probability $p$.

A separate FP network is trained for each code at $p=3\%$. The network runs for $R=20$ iterations on Gross144 and $R=30$ on the three larger codes. With intermediate readouts at iterations $r_1$ and $r_2$ and a final readout at $R$, the training objective is a weighted sum of the BCE losses defined in Eq.~\eqref{eq:fp-bce},
\begin{equation}
\mathcal{L}=0.1\mathcal{L}_{\mathrm{BCE}}^{(r_1)}
+0.2\mathcal{L}_{\mathrm{BCE}}^{(r_2)}
+0.7\mathcal{L}_{\mathrm{BCE}}^{(R)}.
\label{eq:gross-loss}
\end{equation}
The intermediate readouts occur halfway and approximately three-quarters of the way through the FP iterations, at $(r_1,r_2)=(10,15)$ for $R=20$ and $(15,23)$ for $R=30$. At test time, the input priors vary with $p$ while the network weights remain fixed.

For a given code, all three decoders use the same spacetime Tanner graph. A block failure occurs if the estimated fault configuration violates the detector constraints or gives an incorrect prediction for any of the $12$ logical $Z$ outcomes. For each code, decoder, and physical error rate, the sampling target is met after $50$ block failures or a fixed number of shots (at least $2^{21}$), whichever comes first. Appendix~\ref{app:gross} gives the training curves, decoder settings, and statistical estimators.

On Gross144, FP+RUSD and Tesseract achieve comparable block LERs per cycle, both below that of RelayBP [Fig.~\ref{fig:gross}(a)]. On the three larger codes, FP+RUSD achieves the lowest LER wherever all three decoders have recorded failures, with RelayBP generally outperforming Tesseract [Fig.~\ref{fig:gross}(b)--(d)]. Averaged geometrically over these values of $p$, the ratio of the RelayBP LER to the FP+RUSD LER is approximately $17.0$ on Gross288, $15.6$ on Gross360, and $183$ on Gross576.

The single-shot latency per cycle is the wall-clock time to decode one complete detector record and return a fault configuration, divided by the $21$ cycles in the window (see Appendix~\ref{app:gross-timing}). The geometric mean latency of FP+RUSD is below $1$~ms per cycle at all data points. FP+RUSD is faster than Tesseract at every point and has a latency comparable to that of RelayBP, especially on the larger codes [Fig.~\ref{fig:gross}(e)--(h)]. The latency of FP+RUSD is also less sensitive to $p$ than those of RelayBP and Tesseract. On Gross288, for example, doubling $p$ from $1.5\%$ to $3\%$ increases the latency per cycle by factors of $1.17$, $3.69$, and $67.4$ for FP+RUSD, RelayBP, and Tesseract, respectively.

\subsection{Feedforward for \texorpdfstring{$T$}{T}-gate injection on Gross288}
\label{sec:surgery}

\begin{figure*}[t]
\centering
\includegraphics[width=\textwidth]{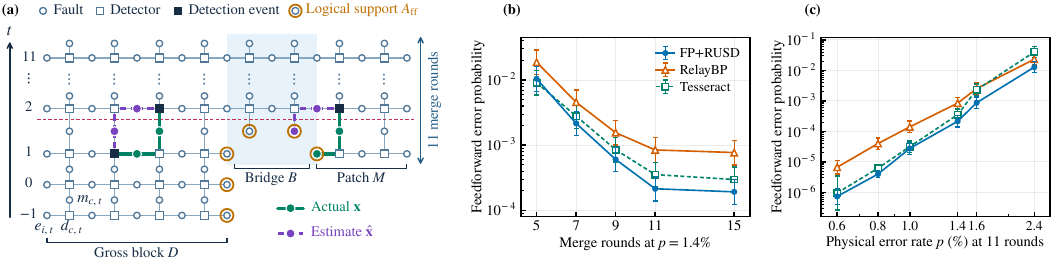}
\caption{\label{fig:surgery}Feedforward for $T$-gate injection by lattice surgery. (a) Schematic spacetime Tanner graph for a joint measurement using repetition codes. The data block $D$ and magic-state patch $M$ merge via bridge qubits $B$. The bridge checks (shaded) have random initial outcomes and first contribute detectors in round $2$. The red dashed line marks the end of round $1$, whose Pauli frame enters the correction of the joint measurement. Gold rings mark the support of $A_{\mathrm{ff}}$, comprising the faults that individually flip $a_{\mathrm{ff}}$ if left uncorrected (see Appendix~\ref{app:surgery}). The actual and estimated paths produce identical detector records, and the decoder recovers the correct feedforward bit in both examples. (b),(c) Feedforward error probability for Gross288 coupled to a distance-$11$ rotated surface-code patch. We vary the number of merge rounds at $p=1.4\%$ in (b) and the physical error rate $p$ at eleven merge rounds in (c). Error bars show $95\%$ Wilson confidence intervals.}
\end{figure*}

To test whether FP can recover a logical measurement outcome at an earlier round, we benchmark the feedforward decision for $T$-gate injection on Gross288. We use the same uniform phenomenological noise model as in Sec.~\ref{sec:gross}. An ideal logical $T$ state is prepared on a separate distance-$11$ rotated surface-code patch $M$. Lattice surgery merges the two blocks using $32$ bridge qubits~\cite{yoder2025tour}. The product of the $20$ new $Z$ checks is $\bar Z_D\bar Z_M$, where $\bar Z_D$ is the logical $Z$ operator on the first logical qubit of the data block. The binary outcome $a_{\mathrm{ff}}$ of this joint measurement determines whether to apply a logical $S$ correction. Appendix~\ref{app:surgery} describes the lattice surgery protocol in detail.

The merge begins after four noisy rounds on Gross288. The first merge round, labeled $1$ in Fig.~\ref{fig:surgery}(a), projects the two blocks onto an eigenspace of $\bar Z_D\bar Z_M$.
To recover $a_{\mathrm{ff}}$ from the parity of the first bridge-check readouts, the decoder must account for both the accumulated data errors through round $1$ and the measurement errors in that round. Later rounds provide additional detector information to infer this earlier outcome.
The distance-$11$ patch limits the joint measurement distance to at most $11$ even though Gross288 has distance $18$. We therefore use eleven merge rounds when varying $p$ and decode using only the record available at the end of the merge.

We apply the FP network trained for the Gross288 memory experiment in Sec.~\ref{sec:gross} directly to the surgery graph without retraining. The comparison of FP+RUSD with RelayBP and Tesseract uses the decoder settings in Appendix~\ref{app:gross}. A failure occurs if the estimated fault configuration violates the detector constraints or gives the wrong feedforward bit. At $p=1.4\%$, the feedforward error probability decreases rapidly from five to eleven merge rounds and then approximately saturates [Fig.~\ref{fig:surgery}(b)]. Across the six physical error rates in Fig.~\ref{fig:surgery}(c), FP+RUSD has a lower estimated feedforward error probability than both RelayBP and Tesseract. The geometric means of the ratios of the RelayBP and Tesseract error probabilities to that of FP+RUSD are $4.61$ and $1.78$, respectively.

At the lower physical error rates in Fig.~\ref{fig:surgery}(c), FP+RUSD and Tesseract have comparable feedforward error probabilities. To investigate the origin of the remaining failures, we sample until FP+RUSD and Tesseract each accumulate $50$ failures at $p=0.8\%$. The estimated configuration has a higher weight than the actual configuration in none of the $50$ failures for FP+RUSD, compared with $13$ of the $50$ failures for Tesseract. The remaining errors are uncorrectable under minimum-weight decoding.

These results demonstrate that the FP network generalizes from memory experiments to a spacetime Tanner graph whose connectivity changes during lattice surgery while retaining its accuracy advantage over both RelayBP and Tesseract.

\subsection{PP296 under circuit-level noise with crosstalk}
\label{sec:xtalk}

\begin{figure}[b]
\centering
\includegraphics[width=\columnwidth]{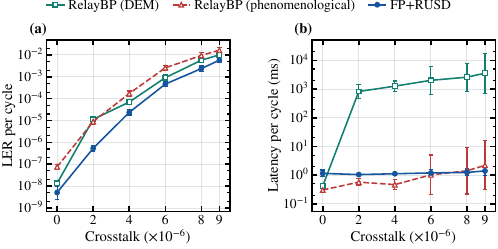}
\caption{\label{fig:xtalk-decoders}Decoding PP296 with RelayBP on the compressed DEM or the phenomenological graph and with FP+RUSD on the phenomenological graph. FP is fine-tuned at each test value of $p_{\mathrm{xt}}$. (a) Block LER per cycle with $95\%$ intervals. (b) Geometric mean single-shot latency per cycle. RelayBP runs on a single CPU core and FP+RUSD on one NVIDIA H100 GPU. For both LER and latency, we use the same sampling procedures and compute the error bars in the same way as in Fig.~\ref{fig:gross}.}
\end{figure}

In trapped-ion QEC, running entangling gates in parallel can shorten the syndrome-extraction cycle~\cite{figgatt2019,lu2019,grzesiak2020}. The gates share collective phonon modes as a quantum bus, which can induce unwanted interactions between ions in different gate pairs~\cite{liu2025crosstalk,tang2026parallel}.
The number of possible crosstalk channels grows quadratically with the number of simultaneous gates. Including these channels in a circuit-level detector error model (DEM)~\cite{gidney2021stim} can substantially increase decoding latency.
An alternative is to decode on the phenomenological graph, which contains only data errors and measurement flips in each round~\cite{dennis2002}. We compute their marginal prior probabilities by propagating physical faults through the Clifford circuit. See Appendix~\ref{app:xtalk-priors} for details.

We consider a six-round $X$-memory experiment on PP296, the girth-six $[[296,78,12]]$ pair-partition code listed in Table~I of Ref.~\cite{okada2026}. Our schedule achieves the minimum depth of eight CNOT layers per round, with $222$ gates in parallel in every layer. The noise model includes two-qubit gate overrotations and crosstalk between simultaneous gates. At nonzero crosstalk, the phenomenological graph contains $2\,738$ mechanisms, compared with $741\,776$ in the compressed DEM. RelayBP runs much faster on the smaller graph, but treating the marginal priors as independent neglects correlations between errors caused by the same fault. When crosstalk dominates, we observe a higher LER for RelayBP on the phenomenological graph than on the DEM.

We fix the average two-qubit gate infidelity due to overrotation at $10^{-3}$ and vary the crosstalk probability $p_{\mathrm{xt}}$ per ion pair from $0$ to $9\times10^{-6}$. Starting from the same Gross288 network, we fine-tune the model at each nonzero $p_{\mathrm{xt}}$.

At every nonzero $p_{\mathrm{xt}}$ in Fig.~\ref{fig:xtalk-decoders}, FP+RUSD achieves a lower estimated block LER per cycle than RelayBP on either graph. At $p_{\mathrm{xt}}=2\times10^{-6}$, for example, switching RelayBP from the DEM to the phenomenological graph reduces the geometric mean latency per cycle from $824$~ms to $0.575$~ms. The corresponding estimated LERs per cycle are $1.14\times10^{-5}$ and $8.95\times10^{-6}$, respectively. On the same phenomenological graph, FP+RUSD achieves an estimated LER of $5.37\times10^{-7}$ at $1.05$~ms per cycle.
At higher crosstalk strengths, RelayBP loses considerable accuracy on the phenomenological graph, while FP+RUSD achieves a low LER on the same graph. Appendix~\ref{app:xtalk-finetuning} further shows that crosstalk-aware training lowers both the test BCE and the LER of FP+RUSD compared with training on samples without crosstalk.

\section{Discussion and outlook}

We have introduced FP+RUSD, a decoder that uses GPU acceleration for both neural network inference and parallel RUSD searches. In simulated quantum memory experiments, FP+RUSD generally achieves lower logical error rates than RelayBP and Tesseract. By sharing parameters across nodes and edges of the same type, FP can generalize to different decoding graphs. In particular, the network trained on the Gross288 memory experiment can be applied directly to lattice surgery without retraining, yielding lower feedforward error probabilities than both baselines. FP can also learn correlations specific to a given noise model. FP learns from samples that include crosstalk between parallel gates, reducing the LER without adding the individual crosstalk channels to the decoding graph.

Independent hard decisions based on the marginal fault probabilities estimated by BP or an ML decoder can violate the detector constraints. Such violations require post-processing, which can account for a substantial fraction of the decoding latency at high physical error rates. In the Gross288 memory experiment, post-processing after FP inference accounts for $8.2\%$ of the total decoding time across all timed shots at $p=1.5\%$ and $21.7\%$ at $p=3\%$. One way to reduce this cost is to check the hard decisions after each message-passing iteration and stop when they satisfy all detector constraints~\cite{maan2025,muller2025}. Another is to include a soft penalty for violations of the detector constraints in the training loss~\cite{liu2019,maan2025}. Combining these approaches with FP could reduce the need for RUSD and thus lower the decoding latency.

The single-shot latency per cycle on Gross288 is comparable to the millisecond-scale QEC cycle times of some trapped-ion and neutral-atom systems, but far exceeds the microsecond-scale cycle times typical of superconducting systems~\cite{battistel2023}. Keeping pace with these shorter cycles may require a smaller FP network and an implementation on field-programmable gate arrays (FPGAs)~\cite{yang2026fpga}. Notably, FP inherits the sparse connectivity of the spacetime Tanner graph, which may facilitate parallel implementation on FPGAs.

While preparing this manuscript, we became aware of the work of Hu et al.~\cite{hu2026}, who also developed a decoder based on message passing. Our decoder differs from theirs in its post-processing, its use of neighbor summaries, and the way it incorporates the parity structure over $\mathbb{F}_2$. On the lifted-product code studied by Hu et al., FP+RUSD achieves a lower LER than their decoder. See Appendix~\ref{app:lp20} for details.

\section*{Code availability}

Code for reproducing the numerical experiments and figures in this work is publicly available on GitHub at \url{https://github.com/GaoxiangTang/FP-RUSD}.

\begin{acknowledgments}
We thank Yukai Wu, Fangxuan Liu, and Xinyang Tian for helpful discussions. This work was supported by the National Natural Science Foundation of China (Grant No.~U2642245) and the Hunan Provincial Major Science and Technology Research Project (Grant No.~2026QK2009).
\end{acknowledgments}

\begin{table*}[t]
\caption{\label{tab:fp-functions}Architecture of the FP network. Layer widths are listed from input to output. Nodes or directed edges of the same type share parameters across the graph and across all FP iterations.}
\renewcommand{\arraystretch}{1.4}
\begin{ruledtabular}
\begin{tabular}{lcclc}
Component & Input & Output & Parameter sets & Layer widths \\
\hline
Mechanism embedding $E_{\tau_i}$ & $\lambda_i$ & $\mathbf{h}_i^{(0)}$ & One per mechanism type & $1\to64\to64$ \\
Detector initialization & None & $\mathbf{c}_{\mathrm{det}}$ & One for all detectors & Trainable vector \\
Neighbor transformation $\phi_{\tau_w\to\tau_v}$ & $\widetilde{\mathbf{h}}_w^{(r)}$ & $K$ features & One per directed edge type & $64\to128\to64$ \\
Message function $f_{\tau_v\to\tau_u}$ & $\widetilde{\mathbf{h}}_v^{(r)},\widetilde{\mathbf{h}}_u^{(r)},\mathbf{C}_{v\setminus u}^{(r)}$ & $\mathbf{m}_{v\to u}^{(r)}$ & One per directed edge type & $192\to128\to64$ \\
Residual update $U_{\tau_v}$ & $\widetilde{\mathbf{h}}_v^{(r)},\mathbf{g}_v^{(r)}$ & $\mathbf{h}_v^{(r+1)}-\mathbf{h}_v^{(r)}$ & One per node type & $128\to128\to64$ \\
Readout $\rho_{\tau_i}$ & $\mathbf{h}_i^{(r)}$ & Scalar logit & One per mechanism type & $64\to64\to1$ \\
\end{tabular}
\end{ruledtabular}
\end{table*}

\begin{table*}[t]
\caption{\label{tab:gross}Gross-code parameters and training settings in Fig.~\ref{fig:gross}. For Gross360 and Gross576 we list the distance upper bounds reported in Refs.~\cite{bravyi2024} and~\cite{symons2026}, respectively. The last column gives the training step with the lowest final-iteration~validation~BCE.}
\begin{ruledtabular}
\renewcommand{\arraystretch}{1.2}
\begin{tabular}{lcccccc}
Code & $L_x\times L_y$ & $a(u,v)$ & $b(u,v)$ & Distance $d$ & FP iterations $R$ & Selected step \\
\hline
Gross144 & $12\times 6$ & $u^3+v+v^2$ & $v^3+u+u^2$ & $12$ & $20$ & $40\,000$ \\
Gross288 & $12\times 12$ & $u^3+v^2+v^7$ & $v^3+u+u^2$ & $18$ & $30$ & $40\,000$ \\
Gross360 & $30\times 6$ & $u^9+v+v^2$ & $v^3+u^{25}+u^{26}$ & $\leq 24$ & $30$ & $36\,000$ \\
Gross576 & $24\times 12$ & $u^{21}+v^7+v^2$ & $v^9+u^{13}+u^{14}$ & $\leq 32$ & $30$ & $37\,000$ \\
\end{tabular}
\end{ruledtabular}
\end{table*}

\onecolumngrid
\newpage
\twocolumngrid
\appendix
\section{Learned functions of the feature-passing network}
\label{app:fp}

Table~\ref{tab:fp-functions} summarizes the components of the FP network described in Sec.~\ref{sec:decoder-design}. The node states, neighbor summaries, and messages have the same dimension, $D=K=D_{\mathrm{msg}}=64$. Each learned map is a multilayer perceptron with one hidden layer and a sigmoid linear unit (SiLU) activation. We concatenate the inputs to the message and update functions. All output layers are linear except that of the neighbor transformation $\phi$, which applies a hyperbolic tangent to each output component.

The neighbor transformation $\phi$ and the message function $f$ each have four independent parameter sets. The four directed edge types are $\mathrm{data}\to\mathrm{det}$, $\mathrm{meas}\to\mathrm{det}$, $\mathrm{det}\to\mathrm{data}$, and $\mathrm{det}\to\mathrm{meas}$. The detector sign, componentwise product, sum of incoming messages, and identity branch of the residual update have no trainable parameters.

For batched evaluation of Eq.~\eqref{eq:fp-product}, we pad shorter neighbor lists with all-ones vectors after transforming the neighbor states and excluding the recipient. This leaves every product unchanged. The hyperbolic tangent allows both signs and bounds each factor in magnitude by one. When several factors are small, the product and its gradients can decay rapidly with node degree. To limit the attenuation at initialization, we give the output layer of each $\phi$ a positive bias. We also initialize the output weights of each $U_{\tau_v}$ close to zero so that the initial residual updates are small.

\section{Gross-code benchmarks}
\label{app:gross}

\subsection{Code constructions}

The Gross codes are bivariate bicycle codes defined by two commuting cyclic shifts $u$ and $v$ along the axes of an $L_x\times L_y$ torus~\cite{bravyi2024,symons2026}. Each site hosts two data qubits, giving $2L_xL_y$ data qubits in total. For the binary matrix polynomials $a=a(u,v)$ and $b=b(u,v)$ in Table~\ref{tab:gross}, the check matrices are
\begin{equation}
H_X=\begin{pmatrix}a&b\end{pmatrix},\qquad
H_Z=\begin{pmatrix}b^{\mathsf T}&a^{\mathsf T}\end{pmatrix}.
\end{equation}
The $X$-error memory experiment uses $H=H_Z$ in the phenomenological noise model of Sec.~\ref{sec:background}. Each check acts on six qubits, and each data qubit participates in three $Z$ checks.

\subsection{Training and decoder settings}

\begin{figure*}[t]
\centering
\includegraphics[width=\textwidth]{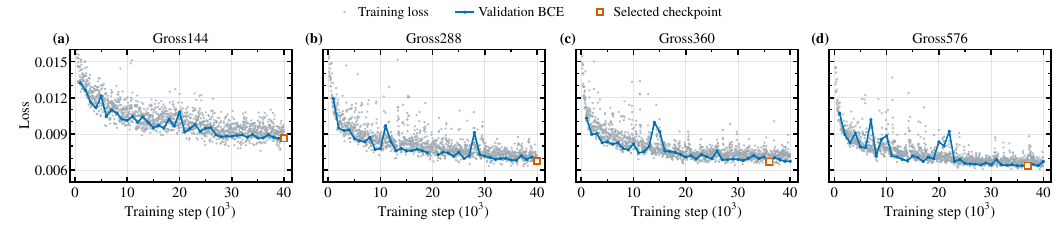}
\caption{\label{fig:gross-training}Training histories at $p=3\%$ on a linear scale near the validation minima. Gray dots give the weighted loss in Eq.~\eqref{eq:gross-loss} averaged over successive groups of $25$ training steps. Blue curves show the final-iteration BCE evaluated every $1000$ steps on a fixed validation set of $4096$ shots per code. Open squares mark the models used for decoding.}
\end{figure*}

Each FP network has $289\,538$ trainable parameters and is trained on an NVIDIA H100 GPU for $40\,000$ AdamW steps with eight freshly sampled shots per step. The initial learning rate is $3\times10^{-4}$, the weight decay is $10^{-4}$, and the gradient norm is clipped at unity. After five consecutive validation checks without sufficient improvement, the learning rate is halved down to a minimum of $10^{-5}$. The training loss occasionally spikes on all four codes. On Gross288, the validation BCE also rises to $6.51\times10^6$ at step $20\,000$ and falls below $10^{-2}$ by the next evaluation. For each code, we select the checkpoint with the lowest validation BCE (Fig.~\ref{fig:gross-training}). For comparison, sum-product BP runs on the same validation sets for the same number of iterations as FP. The resulting BCEs are $0.04554$, $0.05427$, $0.05266$, and $0.05425$ for Gross144, Gross288, Gross360, and Gross576, respectively, all above the range shown in Fig.~\ref{fig:gross-training}.

For RUSD, the Gaussian perturbations of the column reliabilities have standard deviation $2$, and each greedy descent takes at most $64$ steps. 

RelayBP uses the standard setting of~\cite{muller2025}, starting with up to $80$ iterations at a memory strength of $0.125$, followed by at most $300$ relay legs of up to $60$ iterations each. The memory strengths for these legs are drawn uniformly from $[-0.161,0.815]$, and decoding stops at the first converged solution. 

We run Tesseract using the short-beam setting of the \texttt{tesseract-decoder} package~\cite{tesseractsoftware2026}. For each nonzero syndrome, beam climbing runs $16$ searches, one for each detector beam value from $0$ to $15$. Each search skips previously visited residual syndromes and limits the total number of priority-queue insertions to $200\,000$. The detector penalty is set to zero, and error merging and sparsification are disabled. We omit the long-beam setting because it yields higher latency and higher LERs than RelayBP on Gross360 and Gross576 in our benchmarks.

\subsection{Monte Carlo estimates and latency measurements}
\label{app:gross-timing}

Let $N$ denote the number of shots used to estimate the LER and $K$ the number of block failures. For samples stopped at a prescribed failure count $k$, the estimate of $P_{\mathrm{block}}$ is $(k-1)/(N-1)$, where $N$ is the index of the $k$th failure, and the error bars follow from the inverse-binomial distribution.
For samples evaluated at a fixed number of shots $N$ with $K>0$, we estimate $P_{\mathrm{block}}$ by $K/N$ and report the two-sided $95\%$ Clopper--Pearson confidence interval.
For $K=0$, we report the one-sided $95\%$ Clopper--Pearson upper bound $1-0.05^{1/N}$ on $P_{\mathrm{block}}$, corresponding to $1-0.05^{1/(21N)}$ per cycle.
The conversion to a per-cycle LER in Fig.~\ref{fig:gross} applies to both the estimate and the endpoints of each $95\%$ interval.

We next describe the single-shot latency measurements. For FP+RUSD, a single NVIDIA H100 GPU performs network inference and the RUSD searches described in Sec.~\ref{sec:rusd}. The CPU generates the Gaussian perturbations for the first set of trials during FP inference. If the hard decision violates the detector constraints, the GPU runs the first $16$ trials in parallel and then runs eight trials at a time until the stopping criterion is met. For each code and physical error rate, we time $50$ shots individually after four warm-up shots. The measured time includes data transfers between the host and the GPU. RelayBP and Tesseract each process one shot at a time on a single Intel Xeon Platinum 8558 CPU core. The single-shot latency defined here reflects how soon the decoder can return an estimated fault configuration after receiving a complete syndrome record. For batched GPU decoding, the amortized latency per cycle is obtained by dividing the total wall-clock time by both the batch size and the number of cycles per shot~\cite{gu2026}. It therefore does not give the response time for an individual record.

\section{Feedforward for \texorpdfstring{$T$}{T}-gate injection on Gross288}
\label{app:surgery}

To apply a $T$ gate to a logical qubit in state $\lvert\Psi\rangle$ in the data block $D$, we prepare a separate patch $M$ in the logical magic state $T\lvert+\rangle$. The protocol begins with a joint measurement of $\bar Z_D\bar Z_M$ by lattice surgery, followed by a measurement of $\bar X_M$. Let $a$ and $b$ denote the respective outcomes, with eigenvalues $+1$ and $-1$ encoded as $0$ and $1$. Up to a global phase, the target qubit is left in the state
\begin{equation}
Z^b S^{-a} T\lvert\Psi\rangle.
\end{equation}
We track $Z^b$ in the Pauli frame and apply $S$ if $a=1$. The benchmark in Sec.~\ref{sec:surgery} tests only the recovery of $a$, which we denote by $a_{\mathrm{ff}}$.

Our model uses the merged checks of the code--factory adapter in Fig.~14 of Ref.~\cite{yoder2025tour}. Each of the $20$ qubits supporting $\bar Z_D$ on Gross288 corresponds to a vertex of the adapter graph. The eleven qubits supporting $\bar Z_M$ along one boundary of the rotated surface-code patch map one-to-one to eleven consecutive vertices on a path in this graph. The adjacent surface-code $X$ checks extend to the corresponding bridge qubits along the path. Each vertex check acts with $Z$ on its Gross288 qubit, its patch qubit if present, and the bridge qubits on its incident edges. Each of the $32$ bridge qubits therefore appears twice in the product of all vertex checks, leaving exactly $\bar Z_D\bar Z_M$.

Let $s_{v,1}$ be the measured syndrome bit of vertex check $v$ in the first merge round. The raw joint outcome is
\begin{equation}
a_{\mathrm{raw}}=\bigoplus_{v=1}^{20}s_{v,1}.
\end{equation}
These checks have no prior reference values, so their first detectors are $d_{v,2}=s_{v,2}\oplus s_{v,1}$. Let $\mathbf z_D$ and $\mathbf z_M$ be the binary supports of $\bar Z_D$ and $\bar Z_M$, and let $\mathbf f_D(1)$ and $\mathbf f_M(1)$ be the accumulated $X$ errors just before the first joint measurement. The corrected feedforward bit is
\begin{equation}
\begin{aligned}
a_{\mathrm{ff}} &= a_{\mathrm{raw}}\oplus A_{\mathrm{ff}}\mathbf{x},\\
A_{\mathrm{ff}}\mathbf{x}
&= \mathbf z_D\cdot\mathbf f_D(1)
\oplus\mathbf z_M\cdot\mathbf f_M(1)
\oplus\bigoplus_{v=1}^{20}m_{v,1}.
\end{aligned}
\end{equation}
Thus the binary row $A_{\mathrm{ff}}$ selects data errors on the support of $\bar Z_D$ in the four rounds preceding the merge and in round $1$, data errors on the support of $\bar Z_M$ in round $1$, and measurement errors on the $20$ vertex checks in round $1$. Later rounds contribute detector information for estimating $\mathbf{x}$. The decoder chooses $\hat a=a_{\mathrm{raw}}\oplus A_{\mathrm{ff}}\hat{\mathbf{x}}$, so the decision error is
\begin{equation}
\hat a\oplus a_{\mathrm{ff}}=A_{\mathrm{ff}}(\mathbf{x}\oplus\hat{\mathbf{x}}).
\end{equation}

\section{PP296 benchmark with parallel-gate crosstalk}
\label{app:xtalk}

\subsection{Calculation of marginal priors}
\label{app:xtalk-priors}

In the experiment of Sec.~\ref{sec:xtalk}, we prepare the data qubits in $\lvert+\rangle$, measure both types of checks for six rounds, and read out the data in the $X$ basis. After Pauli twirling, an overrotation of a CNOT with control $c$ and target $t$ produces the error $Z_cX_t$ with probability $1.25\times10^{-3}$. Each pair of ions in different CNOTs in the same layer independently undergoes a two-qubit Pauli error with probability $p_{\mathrm{xt}}$. The Pauli operator on each ion is $Z$ for a control and $X$ for a target. At $p_{\mathrm{xt}}=6\times10^{-6}$, the $442$ crosstalk channels involving each control contribute a combined $Z$-error probability of approximately $2.6\times10^{-3}$ per layer, more than twice that due to overrotation. All other operations are ideal. A block failure occurs if the estimated configuration violates a detector constraint or predicts any of the $78$ logical $X$ outcomes incorrectly.

Let $\mathbf f_t$ denote the accumulated data $Z$ errors in round $t$, evaluated on each qubit at the second of its three $X$-check CNOTs. We set $\mathbf f_0=0$ and take $\mathbf f_7$ at final readout. In the notation of Sec.~\ref{sec:background}, $\mathbf e_t=\mathbf f_t\oplus\mathbf f_{t-1}$ and $\mathbf m_t=\mathbf s_t\oplus H_X\mathbf f_t$, where $\mathbf s_t$ is the measured $X$ syndrome and $\mathbf m_0=\mathbf m_7=0$. The fault configuration $\mathbf x$ on the phenomenological graph thus contains $7\times296$ data-error bits and $6\times111$ measurement-flip bits.

Let $M_{ij}=1$ if propagating circuit fault $j$ through the Clifford circuit flips $x_i$, and $M_{ij}=0$ otherwise. For independent fault indicators $u_j$ with probabilities $r_j$, we have $\mathbf x=M\mathbf u$ over $\mathbb F_2$. The prior for $x_i$ is the probability that an odd number of the faults affecting it occur,
\begin{equation}
p_i=\Pr(x_i=1)=\frac{1}{2}\left[1-\prod_{j:M_{ij}=1}(1-2r_j)\right].
\label{eq:xtalk-prior}
\end{equation}
A crosstalk fault between two $X$-check ancillas, for example, flips both outcomes. Equation~\eqref{eq:xtalk-prior} gives each marginal exactly, but neglects the correlation. To construct the compressed DEM, we discard faults that flip neither detectors nor logical observables and merge faults with identical detector and logical effects~\cite{gidney2021stim}.

\subsection{Fine-tuning under different noise models}
\label{app:xtalk-finetuning}

\begin{figure}[tb]
\centering
\includegraphics[width=\columnwidth]{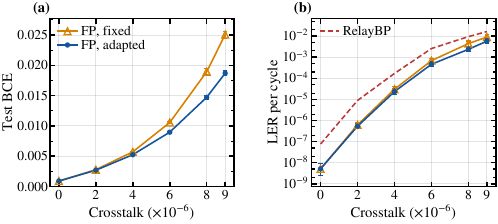}
\caption{\label{fig:xtalk}Fine-tuning FP on PP296 with and without crosstalk. (a) Test BCE after $30$ FP iterations for a network trained without crosstalk (fixed) and networks trained at the respective test values of $p_{\mathrm{xt}}$ (adapted). Error bars show $1.96$ standard errors. (b) Block LER per cycle for the same networks with RUSD post-processing and for RelayBP on the same phenomenological graph. We use the same stopping criteria and confidence interval construction as in Fig.~\ref{fig:gross}. }
\end{figure}

Each network is fine-tuned for $10\,000$ AdamW steps using Eq.~\eqref{eq:gross-loss} with $(r_1,r_2,R)=(15,23,30)$. We select the checkpoint with the lowest final-iteration validation BCE. Both models use the same marginal priors computed at the test value of $p_{\mathrm{xt}}$. RelayBP and RUSD use the settings in Appendix~\ref{app:gross}.

At every nonzero $p_{\mathrm{xt}}$ in Fig.~\ref{fig:xtalk}, the adapted model yields a lower test BCE and a lower estimated LER than the fixed model. At $p_{\mathrm{xt}}=6\times10^{-6}$, for example, the test BCE decreases from $0.01056$ to $0.00897$, and the block LER per cycle decreases by $32.9\%$, from $6.92\times10^{-4}$ to $4.64\times10^{-4}$.

\begin{figure*}[tb]
\centering
\includegraphics[width=\textwidth]{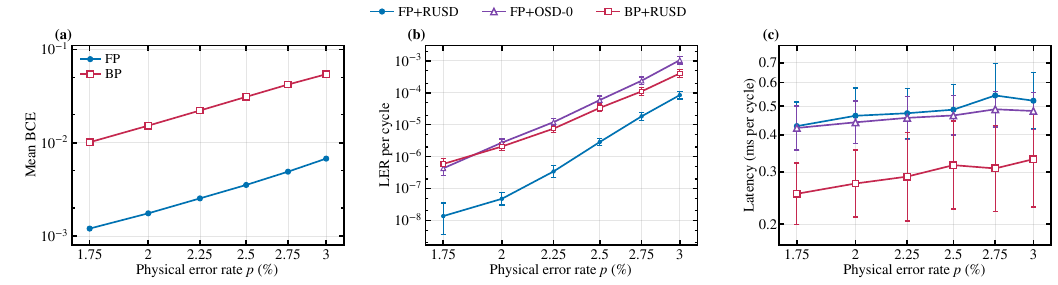}
\caption{\label{fig:ablation}Ablation studies for the Gross288 memory experiment. (a) Mean BCE of FP and sum-product BP after $30$ iterations on the same $4096$ validation shots at each $p$. (b) Block LER per cycle with $95\%$ confidence intervals. The FP+RUSD data in (b) are taken from Fig.~\ref{fig:gross}(b). (c) Single-shot latency per cycle on one NVIDIA H100 GPU. We time all three decoders on the same $50$ shots at each $p$ in random order for each shot. Symbols show geometric means. Error bars show one sample standard deviation on a logarithmic scale.}
\end{figure*}

\begin{figure*}[t]
\centering
\includegraphics[width=\textwidth]{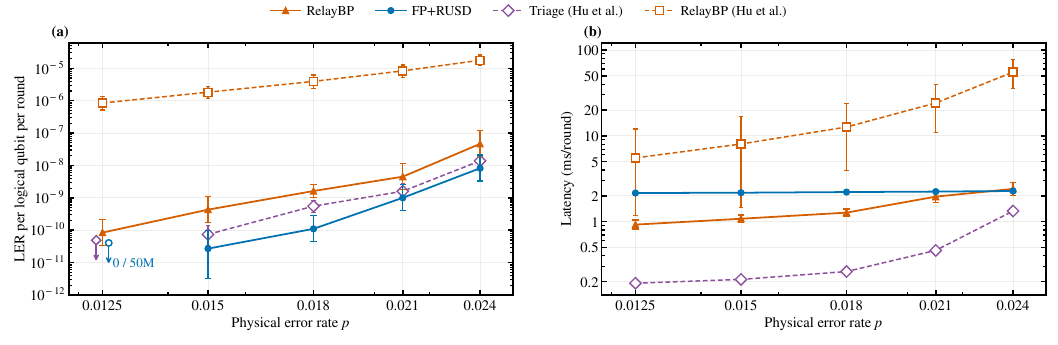}
\caption{\label{fig:lp20}Comparison of (a) LER and (b) latency for FP+RUSD, RelayBP, and Triage on the LP20 code. The FP+RUSD and RelayBP data shown by solid lines come from our numerical experiments, and the RelayBP and Triage data shown by dashed lines are taken from Fig.~3(a) of Ref.~\cite{hu2026} (v2). We divide the reported times per shot by five to obtain the latency per noisy round. The estimated latency for Triage is amortized over a batch of $64$ shots on an NVIDIA H-series GPU, whereas the latency for FP+RUSD is measured for a single shot on an NVIDIA H100 GPU.}
\end{figure*}

\newpage
\section{Ablation studies}
\label{app:ablation}

To assess the contributions of FP and RUSD to decoding accuracy, we compare FP+RUSD with FP+OSD-0 and BP+RUSD in the Gross288 memory experiment. FP+RUSD achieves a lower block LER per cycle than either variant at every physical error rate tested [Fig.~\ref{fig:ablation}(b)]. The lower BCE of FP compared with BP [Fig.~\ref{fig:ablation}(a)] suggests that more accurate estimates of the marginal fault probabilities help RUSD find a fault configuration $\hat{\mathbf{x}}$ with the correct logical effect. With FP, the additional search beyond OSD-0 increases the single-shot latency only slightly [Fig.~\ref{fig:ablation}(c)].

\newpage
\section{Comparison with \texorpdfstring{Ref.~\cite{hu2026}}{Hu et al.}}
\label{app:lp20}

In our simulations, RelayBP achieves a much lower LER and lower latency than reported by Hu et al.~\cite{hu2026}. We use the same RelayBP settings as for the Gross codes (Appendix~\ref{app:gross}). Figure~\ref{fig:lp20} shows that on the LP20 code, FP+RUSD achieves a lower estimated LER than Triage at all four physical error rates for which both decoders have observed failures.

\clearpage
\setlength{\bibsep}{3pt plus 1pt minus 1pt}
\interlinepenalty=10000


\begin{thebibliography}{51}%
\makeatletter
\providecommand \@ifxundefined [1]{%
 \@ifx{#1\undefined}
}%
\providecommand \@ifnum [1]{%
 \ifnum #1\expandafter \@firstoftwo
 \else \expandafter \@secondoftwo
 \fi
}%
\providecommand \@ifx [1]{%
 \ifx #1\expandafter \@firstoftwo
 \else \expandafter \@secondoftwo
 \fi
}%
\providecommand \natexlab [1]{#1}%
\providecommand \enquote  [1]{``#1''}%
\providecommand \bibnamefont  [1]{#1}%
\providecommand \bibfnamefont [1]{#1}%
\providecommand \citenamefont [1]{#1}%
\providecommand \href@noop [0]{\@secondoftwo}%
\providecommand \href [0]{\begingroup \@sanitize@url \@href}%
\providecommand \@href[1]{\@@startlink{#1}\@@href}%
\providecommand \@@href[1]{\endgroup#1\@@endlink}%
\providecommand \@sanitize@url [0]{\catcode `\\12\catcode `\$12\catcode
  `\&12\catcode `\#12\catcode `\^12\catcode `\_12\catcode `\%12\relax}%
\providecommand \@@startlink[1]{}%
\providecommand \@@endlink[0]{}%
\providecommand \url  [0]{\begingroup\@sanitize@url \@url }%
\providecommand \@url [1]{\endgroup\@href {#1}{\urlprefix }}%
\providecommand \urlprefix  [0]{URL }%
\providecommand \Eprint [0]{\href }%
\providecommand \doibase [0]{https://doi.org/}%
\providecommand \selectlanguage [0]{\@gobble}%
\providecommand \bibinfo  [0]{\@secondoftwo}%
\providecommand \bibfield  [0]{\@secondoftwo}%
\providecommand \translation [1]{[#1]}%
\providecommand \BibitemOpen [0]{}%
\providecommand \bibitemStop [0]{}%
\providecommand \bibitemNoStop [0]{.\EOS\space}%
\providecommand \EOS [0]{\spacefactor3000\relax}%
\providecommand \BibitemShut  [1]{\csname bibitem#1\endcsname}%
\let\auto@bib@innerbib\@empty
\bibitem [{\citenamefont {Shor}(1997)}]{shor1997}%
  \BibitemOpen
  \bibfield  {author} {\bibinfo {author} {\bibfnamefont {P.~W.}\ \bibnamefont
  {Shor}},\ }\bibfield  {title} {\bibinfo {title} {{Polynomial-Time Algorithms
  for Prime Factorization and Discrete Logarithms on a Quantum Computer}},\
  }\href {https://doi.org/10.1137/s0097539795293172} {\bibfield  {journal}
  {\bibinfo  {journal} {SIAM Journal on Computing}\ }\textbf {\bibinfo {volume}
  {26}},\ \bibinfo {pages} {1484} (\bibinfo {year} {1997})}\BibitemShut
  {NoStop}%
\bibitem [{\citenamefont {Shor}(1995)}]{shor1995}%
  \BibitemOpen
  \bibfield  {author} {\bibinfo {author} {\bibfnamefont {P.~W.}\ \bibnamefont
  {Shor}},\ }\bibfield  {title} {\bibinfo {title} {{Scheme for reducing
  decoherence in quantum computer memory}},\ }\href
  {https://doi.org/10.1103/physreva.52.r2493} {\bibfield  {journal} {\bibinfo
  {journal} {Physical Review A}\ }\textbf {\bibinfo {volume} {52}},\ \bibinfo
  {pages} {R2493} (\bibinfo {year} {1995})}\BibitemShut {NoStop}%
\bibitem [{\citenamefont {Steane}(1996)}]{steane1996}%
  \BibitemOpen
  \bibfield  {author} {\bibinfo {author} {\bibfnamefont {A.~M.}\ \bibnamefont
  {Steane}},\ }\bibfield  {title} {\bibinfo {title} {{Error Correcting Codes in
  Quantum Theory}},\ }\href {https://doi.org/10.1103/physrevlett.77.793}
  {\bibfield  {journal} {\bibinfo  {journal} {Physical Review Letters}\
  }\textbf {\bibinfo {volume} {77}},\ \bibinfo {pages} {793} (\bibinfo {year}
  {1996})}\BibitemShut {NoStop}%
\bibitem [{\citenamefont {Panteleev}\ and\ \citenamefont
  {Kalachev}(2022)}]{panteleev2022}%
  \BibitemOpen
  \bibfield  {author} {\bibinfo {author} {\bibfnamefont {P.}~\bibnamefont
  {Panteleev}}\ and\ \bibinfo {author} {\bibfnamefont {G.}~\bibnamefont
  {Kalachev}},\ }\bibfield  {title} {\bibinfo {title} {{Asymptotically good
  Quantum and locally testable classical LDPC codes}},\ }in\ \href
  {https://doi.org/10.1145/3519935.3520017} {\emph {\bibinfo {booktitle}
  {Proceedings of the 54th Annual ACM SIGACT Symposium on Theory of
  Computing}}}\ (\bibinfo  {publisher} {ACM},\ \bibinfo {address} {New York,
  NY, USA},\ \bibinfo {year} {2022})\ pp.\ \bibinfo {pages}
  {375--388}\BibitemShut {NoStop}%
\bibitem [{\citenamefont {Bravyi}\ \emph {et~al.}(2024)\citenamefont {Bravyi},
  \citenamefont {Cross}, \citenamefont {Gambetta}, \citenamefont {Maslov},
  \citenamefont {Rall},\ and\ \citenamefont {Yoder}}]{bravyi2024}%
  \BibitemOpen
  \bibfield  {author} {\bibinfo {author} {\bibfnamefont {S.}~\bibnamefont
  {Bravyi}}, \bibinfo {author} {\bibfnamefont {A.~W.}\ \bibnamefont {Cross}},
  \bibinfo {author} {\bibfnamefont {J.~M.}\ \bibnamefont {Gambetta}}, \bibinfo
  {author} {\bibfnamefont {D.}~\bibnamefont {Maslov}}, \bibinfo {author}
  {\bibfnamefont {P.}~\bibnamefont {Rall}},\ and\ \bibinfo {author}
  {\bibfnamefont {T.~J.}\ \bibnamefont {Yoder}},\ }\bibfield  {title} {\bibinfo
  {title} {{High-threshold and low-overhead fault-tolerant quantum memory}},\
  }\href {https://doi.org/10.1038/s41586-024-07107-7} {\bibfield  {journal}
  {\bibinfo  {journal} {Nature}\ }\textbf {\bibinfo {volume} {627}},\ \bibinfo
  {pages} {778} (\bibinfo {year} {2024})}\BibitemShut {NoStop}%
\bibitem [{\citenamefont {Cain}\ \emph {et~al.}(2026)\citenamefont {Cain},
  \citenamefont {Xu}, \citenamefont {King}, \citenamefont {Picard},
  \citenamefont {Levine}, \citenamefont {Endres}, \citenamefont {Preskill},
  \citenamefont {Huang},\ and\ \citenamefont {Bluvstein}}]{cain2026}%
  \BibitemOpen
  \bibfield  {author} {\bibinfo {author} {\bibfnamefont {M.}~\bibnamefont
  {Cain}}, \bibinfo {author} {\bibfnamefont {Q.}~\bibnamefont {Xu}}, \bibinfo
  {author} {\bibfnamefont {R.}~\bibnamefont {King}}, \bibinfo {author}
  {\bibfnamefont {L.~R.~B.}\ \bibnamefont {Picard}}, \bibinfo {author}
  {\bibfnamefont {H.}~\bibnamefont {Levine}}, \bibinfo {author} {\bibfnamefont
  {M.}~\bibnamefont {Endres}}, \bibinfo {author} {\bibfnamefont
  {J.}~\bibnamefont {Preskill}}, \bibinfo {author} {\bibfnamefont {H.-Y.}\
  \bibnamefont {Huang}},\ and\ \bibinfo {author} {\bibfnamefont
  {D.}~\bibnamefont {Bluvstein}},\ }\href {https://arxiv.org/abs/2603.28627}
  {\bibinfo {title} {Shor's algorithm is possible with as few as 10,000
  reconfigurable atomic qubits}} (\bibinfo {year} {2026}),\ \Eprint
  {https://arxiv.org/abs/2603.28627} {arXiv:2603.28627 [quant-ph]} \BibitemShut
  {NoStop}%
\bibitem [{\citenamefont {Paetznick}\ \emph {et~al.}(2024)\citenamefont
  {Paetznick}, \citenamefont {da~Silva}, \citenamefont {Ryan-Anderson},
  \citenamefont {Bello-Rivas}, \citenamefont {III}, \citenamefont
  {Chernoguzov}, \citenamefont {Dreiling}, \citenamefont {Foltz}, \citenamefont
  {Frachon}, \citenamefont {Gaebler}, \citenamefont {Gatterman}, \citenamefont
  {Grans-Samuelsson}, \citenamefont {Gresh}, \citenamefont {Hayes},
  \citenamefont {Hewitt}, \citenamefont {Holliman}, \citenamefont {Horst},
  \citenamefont {Johansen}, \citenamefont {Lucchetti}, \citenamefont
  {Matsuoka}, \citenamefont {Mills}, \citenamefont {Moses}, \citenamefont
  {Neyenhuis}, \citenamefont {Paz}, \citenamefont {Pino}, \citenamefont
  {Siegfried}, \citenamefont {Sundaram}, \citenamefont {Tom}, \citenamefont
  {Wernli}, \citenamefont {Zanner}, \citenamefont {Stutz},\ and\ \citenamefont
  {Svore}}]{paetznick2024}%
  \BibitemOpen
  \bibfield  {author} {\bibinfo {author} {\bibfnamefont {A.}~\bibnamefont
  {Paetznick}} \emph {et~al.},\ }\href {https://arxiv.org/abs/2404.02280}
  {\bibinfo {title} {Demonstration of logical qubits and repeated error
  correction with better-than-physical error rates}} (\bibinfo {year} {2024}),\
  \Eprint {https://arxiv.org/abs/2404.02280} {arXiv:2404.02280 [quant-ph]}
  \BibitemShut {NoStop}%
\bibitem [{\citenamefont {Berthusen}\ \emph {et~al.}(2026)\citenamefont
  {Berthusen}, \citenamefont {Lavasani}, \citenamefont {Benhemou},
  \citenamefont {Allman}, \citenamefont {Dreiling}, \citenamefont {Estey},
  \citenamefont {Foltz}, \citenamefont {Jacobs}, \citenamefont {Mills},
  \citenamefont {Park}, \citenamefont {Reed}, \citenamefont {Hayes},
  \citenamefont {Metodi},\ and\ \citenamefont {Potter}}]{berthusen2026}%
  \BibitemOpen
  \bibfield  {author} {\bibinfo {author} {\bibfnamefont {N.}~\bibnamefont
  {Berthusen}} \emph {et~al.},\ }\href {https://arxiv.org/abs/2609.03194}
  {\bibinfo {title} {Experimental validation of a compact fault-tolerant
  architecture for trapped ions}} (\bibinfo {year} {2026}),\ \Eprint
  {https://arxiv.org/abs/2609.03194} {arXiv:2609.03194 [quant-ph]} \BibitemShut
  {NoStop}%
\bibitem [{\citenamefont {Bluvstein}\ \emph {et~al.}(2026)\citenamefont
  {Bluvstein}, \citenamefont {Geim}, \citenamefont {Li}, \citenamefont
  {Evered}, \citenamefont {Bonilla~Ataides}, \citenamefont {Baranes},
  \citenamefont {Gu}, \citenamefont {Manovitz}, \citenamefont {Xu},
  \citenamefont {Kalinowski}, \citenamefont {Majidy}, \citenamefont {Kokail},
  \citenamefont {Maskara}, \citenamefont {Trapp}, \citenamefont {Stewart},
  \citenamefont {Hollerith}, \citenamefont {Zhou}, \citenamefont {Gullans},
  \citenamefont {Yelin}, \citenamefont {Greiner}, \citenamefont
  {Vuleti{\'{c}}}, \citenamefont {Cain},\ and\ \citenamefont
  {Lukin}}]{bluvstein2026}%
  \BibitemOpen
  \bibfield  {author} {\bibinfo {author} {\bibfnamefont {D.}~\bibnamefont
  {Bluvstein}} \emph {et~al.},\ }\bibfield  {title} {\bibinfo {title} {{A
  fault-tolerant neutral-atom architecture for universal quantum
  computation}},\ }\href {https://doi.org/10.1038/s41586-025-09848-5}
  {\bibfield  {journal} {\bibinfo  {journal} {Nature}\ }\textbf {\bibinfo
  {volume} {649}},\ \bibinfo {pages} {39} (\bibinfo {year} {2026})}\BibitemShut
  {NoStop}%
\bibitem [{\citenamefont {{Atom Computing and
  Collaborators}}(2026)}]{atom2026toric}%
  \BibitemOpen
  \bibfield  {author} {\bibinfo {author} {\bibnamefont {{Atom Computing and
  Collaborators}}},\ }\href {https://arxiv.org/abs/2606.04079} {\bibinfo
  {title} {Quantum error correction with the toric code}} (\bibinfo {year}
  {2026}),\ \Eprint {https://arxiv.org/abs/2606.04079} {arXiv:2606.04079
  [quant-ph]} \BibitemShut {NoStop}%
\bibitem [{\citenamefont {Lacroix}\ \emph {et~al.}(2025)\citenamefont
  {Lacroix}, \citenamefont {Bourassa}, \citenamefont {Heras}, \citenamefont
  {Zhang}, \citenamefont {Bausch}, \citenamefont {Senior}, \citenamefont
  {Edlich}, \citenamefont {Shutty}, \citenamefont {Sivak}, \citenamefont
  {Bengtsson}, \citenamefont {McEwen}, \citenamefont {Higgott}, \citenamefont
  {Kafri}, \citenamefont {Claes}, \citenamefont {Morvan}, \citenamefont {Chen},
  \citenamefont {Zalcman}, \citenamefont {Madhuk}, \citenamefont {Acharya},
  \citenamefont {Aghababaie~Beni}, \citenamefont {Aigeldinger}, \citenamefont
  {Alcaraz}, \citenamefont {Andersen}, \citenamefont {Ansmann}, \citenamefont
  {Arute}, \citenamefont {Arya}, \citenamefont {Asfaw}, \citenamefont
  {Atalaya}, \citenamefont {Babbush}, \citenamefont {Ballard}, \citenamefont
  {Bardin}, \citenamefont {Bilmes}, \citenamefont {Blackwell}, \citenamefont
  {Bovaird}, \citenamefont {Bowers}, \citenamefont {Brill}, \citenamefont
  {Broughton}, \citenamefont {Browne}, \citenamefont {Buchea}, \citenamefont
  {Buckley}, \citenamefont {Burger}, \citenamefont {Burkett}, \citenamefont
  {Bushnell}, \citenamefont {Cabrera}, \citenamefont {Campero}, \citenamefont
  {Chang}, \citenamefont {Chiaro}, \citenamefont {Chih}, \citenamefont
  {Cleland}, \citenamefont {Cogan}, \citenamefont {Collins}, \citenamefont
  {Conner}, \citenamefont {Courtney}, \citenamefont {Crook}, \citenamefont
  {Curtin}, \citenamefont {Das}, \citenamefont {Demura}, \citenamefont
  {De~Lorenzo}, \citenamefont {Di~Paolo}, \citenamefont {Donohoe},
  \citenamefont {Drozdov}, \citenamefont {Dunsworth}, \citenamefont
  {Eickbusch}, \citenamefont {Elbag}, \citenamefont {Elzouka}, \citenamefont
  {Erickson}, \citenamefont {Ferreira}, \citenamefont {Flores~Burgos},
  \citenamefont {Forati}, \citenamefont {Fowler}, \citenamefont {Foxen},
  \citenamefont {Ganjam}, \citenamefont {Garcia}, \citenamefont {Gasca},
  \citenamefont {Genois}, \citenamefont {Giang}, \citenamefont {Gilboa},
  \citenamefont {Gosula}, \citenamefont {Grajales~Dau}, \citenamefont
  {Graumann}, \citenamefont {Greene}, \citenamefont {Gross}, \citenamefont
  {Ha}, \citenamefont {Habegger}, \citenamefont {Hansen}, \citenamefont
  {Harrigan}, \citenamefont {Harrington}, \citenamefont {Heslin}, \citenamefont
  {Heu}, \citenamefont {Hiltermann}, \citenamefont {Hilton}, \citenamefont
  {Hong}, \citenamefont {Huang}, \citenamefont {Huff}, \citenamefont {Huggins},
  \citenamefont {Jeffrey}, \citenamefont {Jiang}, \citenamefont {Jin},
  \citenamefont {Joshi}, \citenamefont {Juhas}, \citenamefont {Kabel},
  \citenamefont {Kang}, \citenamefont {Karamlou}, \citenamefont {Kechedzhi},
  \citenamefont {Khaire}, \citenamefont {Khattar}, \citenamefont {Khezri},
  \citenamefont {Kim}, \citenamefont {Klimov}, \citenamefont {Kobrin},
  \citenamefont {Korotkov}, \citenamefont {Kostritsa}, \citenamefont
  {Kreikebaum}, \citenamefont {Kurilovich}, \citenamefont {Landhuis},
  \citenamefont {Lange-Dei}, \citenamefont {Langley}, \citenamefont {Laptev},
  \citenamefont {Lau}, \citenamefont {Ledford}, \citenamefont {Lee},
  \citenamefont {Lester}, \citenamefont {Le~Guevel}, \citenamefont {Li},
  \citenamefont {Li}, \citenamefont {Lill}, \citenamefont {Livingston},
  \citenamefont {Locharla}, \citenamefont {Lucero}, \citenamefont {Lundahl},
  \citenamefont {Lunt}, \citenamefont {Maloney}, \citenamefont {Mandr{\`{a}}},
  \citenamefont {Martin}, \citenamefont {Martin}, \citenamefont {Maxfield},
  \citenamefont {McClean}, \citenamefont {Meeks}, \citenamefont {Megrant},
  \citenamefont {Miao}, \citenamefont {Molavi}, \citenamefont {Molina},
  \citenamefont {Montazeri}, \citenamefont {Movassagh}, \citenamefont {Neill},
  \citenamefont {Newman}, \citenamefont {Nguyen}, \citenamefont {Nguyen},
  \citenamefont {Ni}, \citenamefont {Niu}, \citenamefont {Oas}, \citenamefont
  {Oliver}, \citenamefont {Orosco}, \citenamefont {Ottosson}, \citenamefont
  {Pizzuto}, \citenamefont {Potter}, \citenamefont {Pritchard}, \citenamefont
  {Quintana}, \citenamefont {Ramachandran}, \citenamefont {Reagor},
  \citenamefont {Resnick}, \citenamefont {Rhodes}, \citenamefont {Roberts},
  \citenamefont {Rosenberg}, \citenamefont {Rosenfeld}, \citenamefont {Rossi},
  \citenamefont {Roushan}, \citenamefont {Sankaragomathi}, \citenamefont
  {Schurkus}, \citenamefont {Shearn}, \citenamefont {Shorter}, \citenamefont
  {Shvarts}, \citenamefont {Small}, \citenamefont {Smith}, \citenamefont
  {Springer}, \citenamefont {Sterling}, \citenamefont {Suchard}, \citenamefont
  {Szasz}, \citenamefont {Sztein}, \citenamefont {Thor}, \citenamefont
  {Tomita}, \citenamefont {Torres}, \citenamefont {Torunbalci}, \citenamefont
  {Vaishnav}, \citenamefont {Vargas}, \citenamefont {Vdovichev}, \citenamefont
  {Vidal}, \citenamefont {Vollgraff~Heidweiller}, \citenamefont {Waltman},
  \citenamefont {Waltz}, \citenamefont {Wang}, \citenamefont {Ware},
  \citenamefont {Weidel}, \citenamefont {White}, \citenamefont {Wong},
  \citenamefont {Woo}, \citenamefont {Woodson}, \citenamefont {Xing},
  \citenamefont {Yao}, \citenamefont {Yeh}, \citenamefont {Ying}, \citenamefont
  {Yoo}, \citenamefont {Yosri}, \citenamefont {Young}, \citenamefont {Zhang},
  \citenamefont {Zhu}, \citenamefont {Zobrist}, \citenamefont {Neven},
  \citenamefont {Kohli}, \citenamefont {Davies}, \citenamefont {Boixo},
  \citenamefont {Kelly}, \citenamefont {Jones}, \citenamefont {Gidney},\ and\
  \citenamefont {Satzinger}}]{google2025colour}%
  \BibitemOpen
  \bibfield  {author} {\bibinfo {author} {\bibfnamefont {N.}~\bibnamefont
  {Lacroix}} \emph {et~al.},\ }\bibfield  {title} {\bibinfo {title} {{Scaling
  and logic in the colour code on a superconducting quantum processor}},\
  }\href {https://doi.org/10.1038/s41586-025-09061-4} {\bibfield  {journal}
  {\bibinfo  {journal} {Nature}\ }\textbf {\bibinfo {volume} {645}},\ \bibinfo
  {pages} {614} (\bibinfo {year} {2025})}\BibitemShut {NoStop}%
\bibitem [{\citenamefont {Wang}\ \emph {et~al.}(2026)\citenamefont {Wang},
  \citenamefont {Lu}, \citenamefont {Zhang}, \citenamefont {Liu}, \citenamefont
  {Chen}, \citenamefont {Wang}, \citenamefont {Wu}, \citenamefont {Xu},
  \citenamefont {Zhu}, \citenamefont {Jin}, \citenamefont {Gao}, \citenamefont
  {Tan}, \citenamefont {Cui}, \citenamefont {Wang}, \citenamefont {Zou},
  \citenamefont {Zhang}, \citenamefont {Li}, \citenamefont {Shen},
  \citenamefont {Zhong}, \citenamefont {Bao}, \citenamefont {Zhu},
  \citenamefont {Han}, \citenamefont {He}, \citenamefont {Shen}, \citenamefont
  {Wang}, \citenamefont {Yang}, \citenamefont {Song}, \citenamefont {Deng},
  \citenamefont {Dong}, \citenamefont {Sun}, \citenamefont {Li}, \citenamefont
  {Ye}, \citenamefont {Jiang}, \citenamefont {Ma}, \citenamefont {Shen},
  \citenamefont {Zhang}, \citenamefont {Li}, \citenamefont {Guo}, \citenamefont
  {Wang}, \citenamefont {Song}, \citenamefont {Wang},\ and\ \citenamefont
  {Deng}}]{wang2026}%
  \BibitemOpen
  \bibfield  {author} {\bibinfo {author} {\bibfnamefont {K.}~\bibnamefont
  {Wang}} \emph {et~al.},\ }\bibfield  {title} {\bibinfo {title}
  {{Demonstration of low-overhead quantum error correction codes}},\ }\href
  {https://doi.org/10.1038/s41567-025-03157-4} {\bibfield  {journal} {\bibinfo
  {journal} {Nature Physics}\ }\textbf {\bibinfo {volume} {22}},\ \bibinfo
  {pages} {308} (\bibinfo {year} {2026})}\BibitemShut {NoStop}%
\bibitem [{\citenamefont {Higgott}\ and\ \citenamefont
  {Gidney}(2025)}]{higgott2025}%
  \BibitemOpen
  \bibfield  {author} {\bibinfo {author} {\bibfnamefont {O.}~\bibnamefont
  {Higgott}}\ and\ \bibinfo {author} {\bibfnamefont {C.}~\bibnamefont
  {Gidney}},\ }\bibfield  {title} {\bibinfo {title} {{Sparse Blossom:
  correcting a million errors per core second with minimum-weight matching}},\
  }\href {https://doi.org/10.22331/q-2025-01-20-1600} {\bibfield  {journal}
  {\bibinfo  {journal} {Quantum}\ }\textbf {\bibinfo {volume} {9}},\ \bibinfo
  {pages} {1600} (\bibinfo {year} {2025})}\BibitemShut {NoStop}%
\bibitem [{\citenamefont {Roffe}\ \emph {et~al.}(2020)\citenamefont {Roffe},
  \citenamefont {White}, \citenamefont {Burton},\ and\ \citenamefont
  {Campbell}}]{roffe2020}%
  \BibitemOpen
  \bibfield  {author} {\bibinfo {author} {\bibfnamefont {J.}~\bibnamefont
  {Roffe}}, \bibinfo {author} {\bibfnamefont {D.~R.}\ \bibnamefont {White}},
  \bibinfo {author} {\bibfnamefont {S.}~\bibnamefont {Burton}},\ and\ \bibinfo
  {author} {\bibfnamefont {E.}~\bibnamefont {Campbell}},\ }\bibfield  {title}
  {\bibinfo {title} {{Decoding across the quantum low-density parity-check code
  landscape}},\ }\href {https://doi.org/10.1103/physrevresearch.2.043423}
  {\bibfield  {journal} {\bibinfo  {journal} {Physical Review Research}\
  }\textbf {\bibinfo {volume} {2}},\ \bibinfo {pages} {043423} (\bibinfo {year}
  {2020})}\BibitemShut {NoStop}%
\bibitem [{\citenamefont {M{\"{u}}ller}\ \emph {et~al.}(2025)\citenamefont
  {M{\"{u}}ller}, \citenamefont {Alexander}, \citenamefont {Beverland},
  \citenamefont {B{\"{u}}hler}, \citenamefont {Johnson}, \citenamefont
  {Maurer},\ and\ \citenamefont {Vandeth}}]{muller2025}%
  \BibitemOpen
  \bibfield  {author} {\bibinfo {author} {\bibfnamefont {T.}~\bibnamefont
  {M{\"{u}}ller}}, \bibinfo {author} {\bibfnamefont {T.}~\bibnamefont
  {Alexander}}, \bibinfo {author} {\bibfnamefont {M.~E.}\ \bibnamefont
  {Beverland}}, \bibinfo {author} {\bibfnamefont {M.}~\bibnamefont
  {B{\"{u}}hler}}, \bibinfo {author} {\bibfnamefont {B.~R.}\ \bibnamefont
  {Johnson}}, \bibinfo {author} {\bibfnamefont {T.}~\bibnamefont {Maurer}},\
  and\ \bibinfo {author} {\bibfnamefont {D.}~\bibnamefont {Vandeth}},\ }\href
  {https://arxiv.org/abs/2506.01779} {\bibinfo {title} {Improved belief
  propagation is sufficient for real-time decoding of quantum memory}}
  (\bibinfo {year} {2025}),\ \Eprint {https://arxiv.org/abs/2506.01779}
  {arXiv:2506.01779 [quant-ph]} \BibitemShut {NoStop}%
\bibitem [{\citenamefont {Beni}\ \emph {et~al.}(2025)\citenamefont {Beni},
  \citenamefont {Higgott},\ and\ \citenamefont {Shutty}}]{beni2025}%
  \BibitemOpen
  \bibfield  {author} {\bibinfo {author} {\bibfnamefont {L.~A.}\ \bibnamefont
  {Beni}}, \bibinfo {author} {\bibfnamefont {O.}~\bibnamefont {Higgott}},\ and\
  \bibinfo {author} {\bibfnamefont {N.}~\bibnamefont {Shutty}},\ }\href
  {https://arxiv.org/abs/2503.10988} {\bibinfo {title} {Tesseract: A
  search-based decoder for quantum error correction}} (\bibinfo {year}
  {2025}),\ \Eprint {https://arxiv.org/abs/2503.10988} {arXiv:2503.10988
  [quant-ph]} \BibitemShut {NoStop}%
\bibitem [{\citenamefont {Caldwell}\ \emph {et~al.}(2025)\citenamefont
  {Caldwell}, \citenamefont {Khazraee}, \citenamefont {Agostini}, \citenamefont
  {Lassiter}, \citenamefont {Simpson}, \citenamefont {Kahalon}, \citenamefont
  {Kanuri}, \citenamefont {Kim}, \citenamefont {Stanwyck}, \citenamefont {Li},
  \citenamefont {Olle}, \citenamefont {Chamberland}, \citenamefont {Howe},
  \citenamefont {Schmitt}, \citenamefont {Lietz}, \citenamefont {McCaskey},
  \citenamefont {Ye}, \citenamefont {Li}, \citenamefont {Magann}, \citenamefont
  {Ostrove}, \citenamefont {Rudinger}, \citenamefont {Blume-Kohout},
  \citenamefont {Young}, \citenamefont {Miller}, \citenamefont {Xu},
  \citenamefont {Huang}, \citenamefont {Siddiqi}, \citenamefont {Lange},
  \citenamefont {Zimmer},\ and\ \citenamefont {Humble}}]{caldwell2025}%
  \BibitemOpen
  \bibfield  {author} {\bibinfo {author} {\bibfnamefont {S.~A.}\ \bibnamefont
  {Caldwell}} \emph {et~al.},\ }\href {https://arxiv.org/abs/2510.25213}
  {\bibinfo {title} {Platform architecture for tight coupling of
  high-performance computing with quantum processors}} (\bibinfo {year}
  {2025}),\ \Eprint {https://arxiv.org/abs/2510.25213} {arXiv:2510.25213
  [quant-ph]} \BibitemShut {NoStop}%
\bibitem [{\citenamefont {Liu}\ and\ \citenamefont {Poulin}(2019)}]{liu2019}%
  \BibitemOpen
  \bibfield  {author} {\bibinfo {author} {\bibfnamefont {Y.-H.}\ \bibnamefont
  {Liu}}\ and\ \bibinfo {author} {\bibfnamefont {D.}~\bibnamefont {Poulin}},\
  }\bibfield  {title} {\bibinfo {title} {{Neural Belief-Propagation Decoders
  for Quantum Error-Correcting Codes}},\ }\href
  {https://doi.org/10.1103/physrevlett.122.200501} {\bibfield  {journal}
  {\bibinfo  {journal} {Physical Review Letters}\ }\textbf {\bibinfo {volume}
  {122}},\ \bibinfo {pages} {200501} (\bibinfo {year} {2019})}\BibitemShut
  {NoStop}%
\bibitem [{\citenamefont {Maan}\ and\ \citenamefont {Paler}(2025)}]{maan2025}%
  \BibitemOpen
  \bibfield  {author} {\bibinfo {author} {\bibfnamefont {A.~S.}\ \bibnamefont
  {Maan}}\ and\ \bibinfo {author} {\bibfnamefont {A.}~\bibnamefont {Paler}},\
  }\bibfield  {title} {\bibinfo {title} {{Machine learning message-passing for
  the scalable decoding of QLDPC codes}},\ }\href
  {https://doi.org/10.1038/s41534-025-01033-w} {\bibfield  {journal} {\bibinfo
  {journal} {npj Quantum Information}\ }\textbf {\bibinfo {volume} {11}},\
  \bibinfo {pages} {78} (\bibinfo {year} {2025})}\BibitemShut {NoStop}%
\bibitem [{\citenamefont {Gu}\ \emph {et~al.}(2026)\citenamefont {Gu},
  \citenamefont {{Bonilla~Ataides}}, \citenamefont {Lukin},\ and\ \citenamefont
  {Yelin}}]{gu2026}%
  \BibitemOpen
  \bibfield  {author} {\bibinfo {author} {\bibfnamefont {A.}~\bibnamefont
  {Gu}}, \bibinfo {author} {\bibfnamefont {J.~P.}\ \bibnamefont
  {{Bonilla~Ataides}}}, \bibinfo {author} {\bibfnamefont {M.~D.}\ \bibnamefont
  {Lukin}},\ and\ \bibinfo {author} {\bibfnamefont {S.~F.}\ \bibnamefont
  {Yelin}},\ }\href {https://arxiv.org/abs/2604.08358} {\bibinfo {title}
  {Scalable neural decoders for practical fault-tolerant quantum computation}}
  (\bibinfo {year} {2026}),\ \Eprint {https://arxiv.org/abs/2604.08358}
  {arXiv:2604.08358 [quant-ph]} \BibitemShut {NoStop}%
\bibitem [{\citenamefont {Chamberland}\ \emph {et~al.}(2026)\citenamefont
  {Chamberland}, \citenamefont {Olle}, \citenamefont {Li}, \citenamefont
  {Thornton},\ and\ \citenamefont {Baratta}}]{chamberland2026}%
  \BibitemOpen
  \bibfield  {author} {\bibinfo {author} {\bibfnamefont {C.}~\bibnamefont
  {Chamberland}}, \bibinfo {author} {\bibfnamefont {J.}~\bibnamefont {Olle}},
  \bibinfo {author} {\bibfnamefont {M.}~\bibnamefont {Li}}, \bibinfo {author}
  {\bibfnamefont {S.}~\bibnamefont {Thornton}},\ and\ \bibinfo {author}
  {\bibfnamefont {I.}~\bibnamefont {Baratta}},\ }\href
  {https://arxiv.org/abs/2604.12841} {\bibinfo {title} {Fast and accurate
  {{AI}}-based pre-decoders for surface codes}} (\bibinfo {year} {2026}),\
  \Eprint {https://arxiv.org/abs/2604.12841} {arXiv:2604.12841 [quant-ph]}
  \BibitemShut {NoStop}%
\bibitem [{\citenamefont {Bausch}\ \emph {et~al.}(2024)\citenamefont {Bausch},
  \citenamefont {Senior}, \citenamefont {Heras}, \citenamefont {Edlich},
  \citenamefont {Davies}, \citenamefont {Newman}, \citenamefont {Jones},
  \citenamefont {Satzinger}, \citenamefont {Niu}, \citenamefont {Blackwell},
  \citenamefont {Holland}, \citenamefont {Kafri}, \citenamefont {Atalaya},
  \citenamefont {Gidney}, \citenamefont {Hassabis}, \citenamefont {Boixo},
  \citenamefont {Neven},\ and\ \citenamefont {Kohli}}]{bausch2024}%
  \BibitemOpen
  \bibfield  {author} {\bibinfo {author} {\bibfnamefont {J.}~\bibnamefont
  {Bausch}} \emph {et~al.},\ }\bibfield  {title} {\bibinfo {title} {{Learning
  high-accuracy error decoding for quantum processors}},\ }\href
  {https://doi.org/10.1038/s41586-024-08148-8} {\bibfield  {journal} {\bibinfo
  {journal} {Nature}\ }\textbf {\bibinfo {volume} {635}},\ \bibinfo {pages}
  {834} (\bibinfo {year} {2024})}\BibitemShut {NoStop}%
\bibitem [{\citenamefont {Senior}\ \emph {et~al.}(2026)\citenamefont {Senior},
  \citenamefont {Edlich}, \citenamefont {Heras}, \citenamefont {Zhang},
  \citenamefont {Higgott}, \citenamefont {Spencer}, \citenamefont {Applebaum},
  \citenamefont {Blackwell}, \citenamefont {Ledford}, \citenamefont
  {{\v{Z}}emgulyt{\.{e}}}, \citenamefont {{\v{Z}}{\'{i}}dek}, \citenamefont
  {Shutty}, \citenamefont {Cowie}, \citenamefont {Li}, \citenamefont {Holland},
  \citenamefont {Brooks}, \citenamefont {Beattie}, \citenamefont {Newman},
  \citenamefont {Davies}, \citenamefont {Jones}, \citenamefont {Boixo},
  \citenamefont {Neven}, \citenamefont {Kohli},\ and\ \citenamefont
  {Bausch}}]{alphaqubit2}%
  \BibitemOpen
  \bibfield  {author} {\bibinfo {author} {\bibfnamefont {A.~W.}\ \bibnamefont
  {Senior}} \emph {et~al.},\ }\href {https://arxiv.org/abs/2512.07737}
  {\bibinfo {title} {A scalable and real-time neural decoder for topological
  quantum codes}} (\bibinfo {year} {2026}),\ \Eprint
  {https://arxiv.org/abs/2512.07737} {arXiv:2512.07737 [quant-ph]} \BibitemShut
  {NoStop}%
\bibitem [{\citenamefont {Bonilla~Ataides}\ \emph {et~al.}(2026)\citenamefont
  {Bonilla~Ataides}, \citenamefont {Gu}, \citenamefont {Yelin},\ and\
  \citenamefont {Lukin}}]{bonillaataides2026}%
  \BibitemOpen
  \bibfield  {author} {\bibinfo {author} {\bibfnamefont {J.~P.}\ \bibnamefont
  {Bonilla~Ataides}}, \bibinfo {author} {\bibfnamefont {A.}~\bibnamefont {Gu}},
  \bibinfo {author} {\bibfnamefont {S.~F.}\ \bibnamefont {Yelin}},\ and\
  \bibinfo {author} {\bibfnamefont {M.~D.}\ \bibnamefont {Lukin}},\ }\bibfield
  {title} {\bibinfo {title} {{Neural Decoders for Universal Quantum
  Algorithms}},\ }\href {https://doi.org/10.1103/vjn1-mbxl} {\bibfield
  {journal} {\bibinfo  {journal} {PRX Intelligence}\ }\textbf {\bibinfo
  {volume} {1}},\ \bibinfo {pages} {013008} (\bibinfo {year}
  {2026})}\BibitemShut {NoStop}%
\bibitem [{\citenamefont {Bhardwaj}\ \emph {et~al.}(2026)\citenamefont
  {Bhardwaj}, \citenamefont {Ma}, \citenamefont {Meister}, \citenamefont
  {King}, \citenamefont {Bluvstein}, \citenamefont {Preskill}, \citenamefont
  {Cain}, \citenamefont {Xu},\ and\ \citenamefont {Huang}}]{bhardwaj2026}%
  \BibitemOpen
  \bibfield  {author} {\bibinfo {author} {\bibfnamefont {A.}~\bibnamefont
  {Bhardwaj}}, \bibinfo {author} {\bibfnamefont {M.}~\bibnamefont {Ma}},
  \bibinfo {author} {\bibfnamefont {N.}~\bibnamefont {Meister}}, \bibinfo
  {author} {\bibfnamefont {R.}~\bibnamefont {King}}, \bibinfo {author}
  {\bibfnamefont {D.}~\bibnamefont {Bluvstein}}, \bibinfo {author}
  {\bibfnamefont {J.}~\bibnamefont {Preskill}}, \bibinfo {author}
  {\bibfnamefont {M.}~\bibnamefont {Cain}}, \bibinfo {author} {\bibfnamefont
  {Q.}~\bibnamefont {Xu}},\ and\ \bibinfo {author} {\bibfnamefont {H.-Y.}\
  \bibnamefont {Huang}},\ }\href {https://arxiv.org/abs/2607.28795} {\bibinfo
  {title} {High-rate {{qLDPC}} processors}} (\bibinfo {year} {2026}),\ \Eprint
  {https://arxiv.org/abs/2607.28795} {arXiv:2607.28795 [quant-ph]} \BibitemShut
  {NoStop}%
\bibitem [{\citenamefont {Skoric}\ \emph {et~al.}(2023)\citenamefont {Skoric},
  \citenamefont {Browne}, \citenamefont {Barnes}, \citenamefont {Gillespie},\
  and\ \citenamefont {Campbell}}]{skoric2023}%
  \BibitemOpen
  \bibfield  {author} {\bibinfo {author} {\bibfnamefont {L.}~\bibnamefont
  {Skoric}}, \bibinfo {author} {\bibfnamefont {D.~E.}\ \bibnamefont {Browne}},
  \bibinfo {author} {\bibfnamefont {K.~M.}\ \bibnamefont {Barnes}}, \bibinfo
  {author} {\bibfnamefont {N.~I.}\ \bibnamefont {Gillespie}},\ and\ \bibinfo
  {author} {\bibfnamefont {E.~T.}\ \bibnamefont {Campbell}},\ }\bibfield
  {title} {\bibinfo {title} {Parallel window decoding enables scalable fault
  tolerant quantum computation},\ }\href
  {https://doi.org/10.1038/s41467-023-42482-1} {\bibfield  {journal} {\bibinfo
  {journal} {Nature Communications}\ }\textbf {\bibinfo {volume} {14}},\
  \bibinfo {pages} {7040} (\bibinfo {year} {2023})}\BibitemShut {NoStop}%
\bibitem [{\citenamefont {Jin}\ \emph {et~al.}(2026)\citenamefont {Jin},
  \citenamefont {Yelin},\ and\ \citenamefont {Gu}}]{jin2026rapids}%
  \BibitemOpen
  \bibfield  {author} {\bibinfo {author} {\bibfnamefont {C.}~\bibnamefont
  {Jin}}, \bibinfo {author} {\bibfnamefont {S.~F.}\ \bibnamefont {Yelin}},\
  and\ \bibinfo {author} {\bibfnamefont {A.}~\bibnamefont {Gu}},\ }\href
  {https://arxiv.org/abs/2611.26447} {\bibinfo {title} {{Scaling classical
  hardware for accurate real-time quantum error correction}}} (\bibinfo {year}
  {2026}),\ \Eprint {https://arxiv.org/abs/2611.26447} {arXiv:2611.26447
  [quant-ph]} \BibitemShut {NoStop}%
\bibitem [{\citenamefont {Kschischang}\ \emph {et~al.}(2001)\citenamefont
  {Kschischang}, \citenamefont {Frey},\ and\ \citenamefont
  {Loeliger}}]{kschischang2001}%
  \BibitemOpen
  \bibfield  {author} {\bibinfo {author} {\bibfnamefont {F.}~\bibnamefont
  {Kschischang}}, \bibinfo {author} {\bibfnamefont {B.}~\bibnamefont {Frey}},\
  and\ \bibinfo {author} {\bibfnamefont {H.-A.}\ \bibnamefont {Loeliger}},\
  }\bibfield  {title} {\bibinfo {title} {{Factor graphs and the sum-product
  algorithm}},\ }\href {https://doi.org/10.1109/18.910572} {\bibfield
  {journal} {\bibinfo  {journal} {IEEE Transactions on Information Theory}\
  }\textbf {\bibinfo {volume} {47}},\ \bibinfo {pages} {498} (\bibinfo {year}
  {2001})}\BibitemShut {NoStop}%
\bibitem [{\citenamefont {Gilmer}\ \emph {et~al.}(2017)\citenamefont {Gilmer},
  \citenamefont {Schoenholz}, \citenamefont {Riley}, \citenamefont {Vinyals},\
  and\ \citenamefont {Dahl}}]{gilmer2017}%
  \BibitemOpen
  \bibfield  {author} {\bibinfo {author} {\bibfnamefont {J.}~\bibnamefont
  {Gilmer}}, \bibinfo {author} {\bibfnamefont {S.~S.}\ \bibnamefont
  {Schoenholz}}, \bibinfo {author} {\bibfnamefont {P.~F.}\ \bibnamefont
  {Riley}}, \bibinfo {author} {\bibfnamefont {O.}~\bibnamefont {Vinyals}},\
  and\ \bibinfo {author} {\bibfnamefont {G.~E.}\ \bibnamefont {Dahl}},\
  }\bibfield  {title} {\bibinfo {title} {Neural message passing for quantum
  chemistry},\ }in\ \href {https://proceedings.mlr.press/v70/gilmer17a.html}
  {\emph {\bibinfo {booktitle} {Proceedings of the 34th International
  Conference on Machine Learning}}},\ \bibinfo {series} {Proceedings of Machine
  Learning Research}, Vol.~\bibinfo {volume} {70},\ \bibinfo {editor} {edited
  by\ \bibinfo {editor} {\bibfnamefont {D.}~\bibnamefont {Precup}}\ and\
  \bibinfo {editor} {\bibfnamefont {Y.~W.}\ \bibnamefont {Teh}}}\ (\bibinfo
  {publisher} {PMLR},\ \bibinfo {address} {Sydney, Australia},\ \bibinfo {year}
  {2017})\ pp.\ \bibinfo {pages} {1263--1272}\BibitemShut {NoStop}%
\bibitem [{\citenamefont {Banfi}\ \emph {et~al.}(2026)\citenamefont {Banfi},
  \citenamefont {Ferrari}, \citenamefont {Favano}, \citenamefont {Tarable},\
  and\ \citenamefont {Barletta}}]{banfi2026}%
  \BibitemOpen
  \bibfield  {author} {\bibinfo {author} {\bibfnamefont {M.}~\bibnamefont
  {Banfi}}, \bibinfo {author} {\bibfnamefont {M.}~\bibnamefont {Ferrari}},
  \bibinfo {author} {\bibfnamefont {A.}~\bibnamefont {Favano}}, \bibinfo
  {author} {\bibfnamefont {A.}~\bibnamefont {Tarable}},\ and\ \bibinfo {author}
  {\bibfnamefont {L.}~\bibnamefont {Barletta}},\ }\href
  {https://arxiv.org/abs/2605.25777} {\bibinfo {title} {Best-first ordered
  statistics decoding of quantum {{LDPC}} codes}} (\bibinfo {year} {2026}),\
  \Eprint {https://arxiv.org/abs/2605.25777} {arXiv:2605.25777 [cs.IT]}
  \BibitemShut {NoStop}%
\bibitem [{\citenamefont {Ryan-Anderson}\ \emph {et~al.}(2021)\citenamefont
  {Ryan-Anderson}, \citenamefont {Bohnet}, \citenamefont {Lee}, \citenamefont
  {Gresh}, \citenamefont {Hankin}, \citenamefont {Gaebler}, \citenamefont
  {Francois}, \citenamefont {Chernoguzov}, \citenamefont {Lucchetti},
  \citenamefont {Brown}, \citenamefont {Gatterman}, \citenamefont {Halit},
  \citenamefont {Gilmore}, \citenamefont {Gerber}, \citenamefont {Neyenhuis},
  \citenamefont {Hayes},\ and\ \citenamefont {Stutz}}]{ryananderson2021}%
  \BibitemOpen
  \bibfield  {author} {\bibinfo {author} {\bibfnamefont {C.}~\bibnamefont
  {Ryan-Anderson}} \emph {et~al.},\ }\bibfield  {title} {\bibinfo {title}
  {{Realization of Real-Time Fault-Tolerant Quantum Error Correction}},\ }\href
  {https://doi.org/10.1103/physrevx.11.041058} {\bibfield  {journal} {\bibinfo
  {journal} {Physical Review X}\ }\textbf {\bibinfo {volume} {11}},\ \bibinfo
  {pages} {041058} (\bibinfo {year} {2021})}\BibitemShut {NoStop}%
\bibitem [{\citenamefont {Yoder}\ \emph {et~al.}(2025)\citenamefont {Yoder},
  \citenamefont {Schoute}, \citenamefont {Rall}, \citenamefont {Pritchett},
  \citenamefont {Gambetta}, \citenamefont {Cross}, \citenamefont {Carroll},\
  and\ \citenamefont {Beverland}}]{yoder2025tour}%
  \BibitemOpen
  \bibfield  {author} {\bibinfo {author} {\bibfnamefont {T.~J.}\ \bibnamefont
  {Yoder}}, \bibinfo {author} {\bibfnamefont {E.}~\bibnamefont {Schoute}},
  \bibinfo {author} {\bibfnamefont {P.}~\bibnamefont {Rall}}, \bibinfo {author}
  {\bibfnamefont {E.}~\bibnamefont {Pritchett}}, \bibinfo {author}
  {\bibfnamefont {J.~M.}\ \bibnamefont {Gambetta}}, \bibinfo {author}
  {\bibfnamefont {A.~W.}\ \bibnamefont {Cross}}, \bibinfo {author}
  {\bibfnamefont {M.}~\bibnamefont {Carroll}},\ and\ \bibinfo {author}
  {\bibfnamefont {M.~E.}\ \bibnamefont {Beverland}},\ }\href
  {https://arxiv.org/abs/2506.03094} {\bibinfo {title} {Tour de gross: A
  modular quantum computer based on bivariate bicycle codes}} (\bibinfo {year}
  {2025}),\ \Eprint {https://arxiv.org/abs/2506.03094} {arXiv:2506.03094
  [quant-ph]} \BibitemShut {NoStop}%
\bibitem [{\citenamefont {Figgatt}\ \emph {et~al.}(2019)\citenamefont
  {Figgatt}, \citenamefont {Ostrander}, \citenamefont {Linke}, \citenamefont
  {Landsman}, \citenamefont {Zhu}, \citenamefont {Maslov},\ and\ \citenamefont
  {Monroe}}]{figgatt2019}%
  \BibitemOpen
  \bibfield  {author} {\bibinfo {author} {\bibfnamefont {C.}~\bibnamefont
  {Figgatt}}, \bibinfo {author} {\bibfnamefont {A.}~\bibnamefont {Ostrander}},
  \bibinfo {author} {\bibfnamefont {N.~M.}\ \bibnamefont {Linke}}, \bibinfo
  {author} {\bibfnamefont {K.~A.}\ \bibnamefont {Landsman}}, \bibinfo {author}
  {\bibfnamefont {D.}~\bibnamefont {Zhu}}, \bibinfo {author} {\bibfnamefont
  {D.}~\bibnamefont {Maslov}},\ and\ \bibinfo {author} {\bibfnamefont
  {C.}~\bibnamefont {Monroe}},\ }\bibfield  {title} {\bibinfo {title} {Parallel
  entangling operations on a universal ion-trap quantum computer},\ }\href
  {https://doi.org/10.1038/s41586-019-1427-5} {\bibfield  {journal} {\bibinfo
  {journal} {Nature}\ }\textbf {\bibinfo {volume} {572}},\ \bibinfo {pages}
  {368} (\bibinfo {year} {2019})}\BibitemShut {NoStop}%
\bibitem [{\citenamefont {Lu}\ \emph {et~al.}(2019)\citenamefont {Lu},
  \citenamefont {Zhang}, \citenamefont {Zhang}, \citenamefont {Chen},
  \citenamefont {Shen}, \citenamefont {Zhang}, \citenamefont {Zhang},\ and\
  \citenamefont {Kim}}]{lu2019}%
  \BibitemOpen
  \bibfield  {author} {\bibinfo {author} {\bibfnamefont {Y.}~\bibnamefont
  {Lu}}, \bibinfo {author} {\bibfnamefont {S.}~\bibnamefont {Zhang}}, \bibinfo
  {author} {\bibfnamefont {K.}~\bibnamefont {Zhang}}, \bibinfo {author}
  {\bibfnamefont {W.}~\bibnamefont {Chen}}, \bibinfo {author} {\bibfnamefont
  {Y.}~\bibnamefont {Shen}}, \bibinfo {author} {\bibfnamefont {J.}~\bibnamefont
  {Zhang}}, \bibinfo {author} {\bibfnamefont {J.-N.}\ \bibnamefont {Zhang}},\
  and\ \bibinfo {author} {\bibfnamefont {K.}~\bibnamefont {Kim}},\ }\bibfield
  {title} {\bibinfo {title} {Global entangling gates on arbitrary ion qubits},\
  }\href {https://doi.org/10.1038/s41586-019-1428-4} {\bibfield  {journal}
  {\bibinfo  {journal} {Nature}\ }\textbf {\bibinfo {volume} {572}},\ \bibinfo
  {pages} {363} (\bibinfo {year} {2019})}\BibitemShut {NoStop}%
\bibitem [{\citenamefont {Liu}\ \emph {et~al.}(2025)\citenamefont {Liu},
  \citenamefont {Tang}, \citenamefont {Duan},\ and\ \citenamefont
  {Wu}}]{liu2025crosstalk}%
  \BibitemOpen
  \bibfield  {author} {\bibinfo {author} {\bibfnamefont {F.}~\bibnamefont
  {Liu}}, \bibinfo {author} {\bibfnamefont {G.}~\bibnamefont {Tang}}, \bibinfo
  {author} {\bibfnamefont {L.}~\bibnamefont {Duan}},\ and\ \bibinfo {author}
  {\bibfnamefont {Y.}~\bibnamefont {Wu}},\ }\bibfield  {title} {\bibinfo
  {title} {Performance analysis for crosstalk errors between parallel
  entangling gates in trapped-ion quantum error correction},\ }\href
  {https://doi.org/10.1103/c7w3-pxls} {\bibfield  {journal} {\bibinfo
  {journal} {Phys. Rev. Appl.}\ }\textbf {\bibinfo {volume} {24}},\ \bibinfo
  {pages} {014032} (\bibinfo {year} {2025})}\BibitemShut {NoStop}%
\bibitem [{\citenamefont {Tang}\ \emph {et~al.}(2026)\citenamefont {Tang},
  \citenamefont {Duan},\ and\ \citenamefont {Wu}}]{tang2026parallel}%
  \BibitemOpen
  \bibfield  {author} {\bibinfo {author} {\bibfnamefont {G.-X.}\ \bibnamefont
  {Tang}}, \bibinfo {author} {\bibfnamefont {L.-M.}\ \bibnamefont {Duan}},\
  and\ \bibinfo {author} {\bibfnamefont {Y.-K.}\ \bibnamefont {Wu}},\ }\href
  {https://arxiv.org/abs/2609.04081} {\bibinfo {title} {Frequency-multiplexed
  parallel gates for quantum {LDPC} codes in a two-dimensional ion crystal}}
  (\bibinfo {year} {2026}),\ \Eprint {https://arxiv.org/abs/2609.04081}
  {arXiv:2609.04081 [quant-ph]} \BibitemShut {NoStop}%
\bibitem [{\citenamefont {Okada}\ and\ \citenamefont
  {Kasai}(2026)}]{okada2026}%
  \BibitemOpen
  \bibfield  {author} {\bibinfo {author} {\bibfnamefont {K.}~\bibnamefont
  {Okada}}\ and\ \bibinfo {author} {\bibfnamefont {K.}~\bibnamefont {Kasai}},\
  }\href {https://arxiv.org/abs/2607.14091} {\bibinfo {title} {Pair-partition
  constructions for {CPM}-based quantum {LDPC} codes}} (\bibinfo {year}
  {2026}),\ \Eprint {https://arxiv.org/abs/2607.14091} {arXiv:2607.14091
  [quant-ph]} \BibitemShut {NoStop}%
\bibitem [{\citenamefont {Gidney}(2021)}]{gidney2021stim}%
  \BibitemOpen
  \bibfield  {author} {\bibinfo {author} {\bibfnamefont {C.}~\bibnamefont
  {Gidney}},\ }\bibfield  {title} {\bibinfo {title} {{Stim}: a fast stabilizer
  circuit simulator},\ }\href {https://doi.org/10.22331/q-2021-07-06-497}
  {\bibfield  {journal} {\bibinfo  {journal} {Quantum}\ }\textbf {\bibinfo
  {volume} {5}},\ \bibinfo {pages} {497} (\bibinfo {year} {2021})}\BibitemShut
  {NoStop}%
\bibitem [{\citenamefont {Dennis}\ \emph {et~al.}(2002)\citenamefont {Dennis},
  \citenamefont {Kitaev}, \citenamefont {Landahl},\ and\ \citenamefont
  {Preskill}}]{dennis2002}%
  \BibitemOpen
  \bibfield  {author} {\bibinfo {author} {\bibfnamefont {E.}~\bibnamefont
  {Dennis}}, \bibinfo {author} {\bibfnamefont {A.}~\bibnamefont {Kitaev}},
  \bibinfo {author} {\bibfnamefont {A.}~\bibnamefont {Landahl}},\ and\ \bibinfo
  {author} {\bibfnamefont {J.}~\bibnamefont {Preskill}},\ }\bibfield  {title}
  {\bibinfo {title} {Topological quantum memory},\ }\href
  {https://doi.org/10.1063/1.1499754} {\bibfield  {journal} {\bibinfo
  {journal} {Journal of Mathematical Physics}\ }\textbf {\bibinfo {volume}
  {43}},\ \bibinfo {pages} {4452} (\bibinfo {year} {2002})}\BibitemShut
  {NoStop}%
\bibitem [{\citenamefont {Bravyi}\ and\ \citenamefont
  {Kitaev}(2005)}]{bravyi2005}%
  \BibitemOpen
  \bibfield  {author} {\bibinfo {author} {\bibfnamefont {S.}~\bibnamefont
  {Bravyi}}\ and\ \bibinfo {author} {\bibfnamefont {A.}~\bibnamefont
  {Kitaev}},\ }\bibfield  {title} {\bibinfo {title} {{Universal quantum
  computation with ideal Clifford gates and noisy ancillas}},\ }\href
  {https://doi.org/10.1103/physreva.71.022316} {\bibfield  {journal} {\bibinfo
  {journal} {Physical Review A}\ }\textbf {\bibinfo {volume} {71}},\ \bibinfo
  {pages} {022316} (\bibinfo {year} {2005})}\BibitemShut {NoStop}%
\bibitem [{\citenamefont {Anderson}\ \emph {et~al.}(2014)\citenamefont
  {Anderson}, \citenamefont {Duclos-Cianci},\ and\ \citenamefont
  {Poulin}}]{anderson2014}%
  \BibitemOpen
  \bibfield  {author} {\bibinfo {author} {\bibfnamefont {J.~T.}\ \bibnamefont
  {Anderson}}, \bibinfo {author} {\bibfnamefont {G.}~\bibnamefont
  {Duclos-Cianci}},\ and\ \bibinfo {author} {\bibfnamefont {D.}~\bibnamefont
  {Poulin}},\ }\bibfield  {title} {\bibinfo {title} {{Fault-Tolerant Conversion
  between the Steane and Reed-Muller Quantum Codes}},\ }\href
  {https://doi.org/10.1103/physrevlett.113.080501} {\bibfield  {journal}
  {\bibinfo  {journal} {Physical Review Letters}\ }\textbf {\bibinfo {volume}
  {113}},\ \bibinfo {pages} {080501} (\bibinfo {year} {2014})}\BibitemShut
  {NoStop}%
\bibitem [{\citenamefont {Gidney}\ \emph {et~al.}(2024)\citenamefont {Gidney},
  \citenamefont {Shutty},\ and\ \citenamefont {Jones}}]{gidney2024}%
  \BibitemOpen
  \bibfield  {author} {\bibinfo {author} {\bibfnamefont {C.}~\bibnamefont
  {Gidney}}, \bibinfo {author} {\bibfnamefont {N.}~\bibnamefont {Shutty}},\
  and\ \bibinfo {author} {\bibfnamefont {C.}~\bibnamefont {Jones}},\ }\href
  {https://arxiv.org/abs/2409.17595} {\bibinfo {title} {Magic state
  cultivation: growing {{T}} states as cheap as {{CNOT}} gates}} (\bibinfo
  {year} {2024}),\ \Eprint {https://arxiv.org/abs/2409.17595} {arXiv:2409.17595
  [quant-ph]} \BibitemShut {NoStop}%
\bibitem [{\citenamefont {Tan}\ \emph {et~al.}(2023)\citenamefont {Tan},
  \citenamefont {Zhang}, \citenamefont {Chao}, \citenamefont {Shi},\ and\
  \citenamefont {Chen}}]{tan2023}%
  \BibitemOpen
  \bibfield  {author} {\bibinfo {author} {\bibfnamefont {X.}~\bibnamefont
  {Tan}}, \bibinfo {author} {\bibfnamefont {F.}~\bibnamefont {Zhang}}, \bibinfo
  {author} {\bibfnamefont {R.}~\bibnamefont {Chao}}, \bibinfo {author}
  {\bibfnamefont {Y.}~\bibnamefont {Shi}},\ and\ \bibinfo {author}
  {\bibfnamefont {J.}~\bibnamefont {Chen}},\ }\bibfield  {title} {\bibinfo
  {title} {Scalable surface-code decoders with parallelization in time},\
  }\href {https://doi.org/10.1103/PRXQuantum.4.040344} {\bibfield  {journal}
  {\bibinfo  {journal} {PRX Quantum}\ }\textbf {\bibinfo {volume} {4}},\
  \bibinfo {pages} {040344} (\bibinfo {year} {2023})}\BibitemShut {NoStop}%
\bibitem [{\citenamefont {Hamilton}\ \emph {et~al.}(2017)\citenamefont
  {Hamilton}, \citenamefont {Ying},\ and\ \citenamefont
  {Leskovec}}]{hamilton2017}%
  \BibitemOpen
  \bibfield  {author} {\bibinfo {author} {\bibfnamefont {W.}~\bibnamefont
  {Hamilton}}, \bibinfo {author} {\bibfnamefont {Z.}~\bibnamefont {Ying}},\
  and\ \bibinfo {author} {\bibfnamefont {J.}~\bibnamefont {Leskovec}},\
  }\bibfield  {title} {\bibinfo {title} {{Inductive Representation Learning on
  Large Graphs}},\ }in\ \href
  {https://proceedings.neurips.cc/paper_files/paper/2017/hash/5dd9db5e033da9c6fb5ba83c7a7ebea9-Abstract.html}
  {\emph {\bibinfo {booktitle} {Advances in Neural Information Processing
  Systems}}},\ Vol.~\bibinfo {volume} {30},\ \bibinfo {editor} {edited by\
  \bibinfo {editor} {\bibfnamefont {I.}~\bibnamefont {Guyon}}, \bibinfo
  {editor} {\bibfnamefont {U.~V.}\ \bibnamefont {Luxburg}}, \bibinfo {editor}
  {\bibfnamefont {S.}~\bibnamefont {Bengio}}, \bibinfo {editor} {\bibfnamefont
  {H.}~\bibnamefont {Wallach}}, \bibinfo {editor} {\bibfnamefont
  {R.}~\bibnamefont {Fergus}}, \bibinfo {editor} {\bibfnamefont
  {S.}~\bibnamefont {Vishwanathan}},\ and\ \bibinfo {editor} {\bibfnamefont
  {R.}~\bibnamefont {Garnett}}}\ (\bibinfo  {publisher} {Curran Associates,
  Inc.},\ \bibinfo {address} {Long Beach, CA, USA},\ \bibinfo {year} {2017})\
  pp.\ \bibinfo {pages} {1024--1034}\BibitemShut {NoStop}%
\bibitem [{\citenamefont {Bishop}(2006)}]{bishop2006}%
  \BibitemOpen
  \bibfield  {author} {\bibinfo {author} {\bibfnamefont {C.~M.}\ \bibnamefont
  {Bishop}},\ }\href {https://link.springer.com/book/9780387310732} {\emph
  {\bibinfo {title} {Pattern Recognition and Machine Learning}}},\ Information
  Science and Statistics\ (\bibinfo  {publisher} {Springer},\ \bibinfo
  {address} {New York, NY},\ \bibinfo {year} {2006})\BibitemShut {NoStop}%
\bibitem [{\citenamefont {Symons}\ \emph {et~al.}(2026)\citenamefont {Symons},
  \citenamefont {Rajput},\ and\ \citenamefont {Browne}}]{symons2026}%
  \BibitemOpen
  \bibfield  {author} {\bibinfo {author} {\bibfnamefont {B.~C.~B.}\
  \bibnamefont {Symons}}, \bibinfo {author} {\bibfnamefont {A.}~\bibnamefont
  {Rajput}},\ and\ \bibinfo {author} {\bibfnamefont {D.~E.}\ \bibnamefont
  {Browne}},\ }\href {https://arxiv.org/abs/2511.13560} {\bibinfo {title}
  {{Sequences of Bivariate Bicycle Codes from Covering Graphs}}} (\bibinfo
  {year} {2026}),\ \Eprint {https://arxiv.org/abs/2511.13560} {arXiv:2511.13560
  [quant-ph]} \BibitemShut {NoStop}%
\bibitem [{\citenamefont {Grzesiak}\ \emph {et~al.}(2020)\citenamefont
  {Grzesiak}, \citenamefont {Bl{\"u}mel}, \citenamefont {Wright}, \citenamefont
  {Beck}, \citenamefont {Pisenti}, \citenamefont {Li}, \citenamefont {Chaplin},
  \citenamefont {Amini}, \citenamefont {Debnath}, \citenamefont {Chen},\ and\
  \citenamefont {Nam}}]{grzesiak2020}%
  \BibitemOpen
  \bibfield  {author} {\bibinfo {author} {\bibfnamefont {N.}~\bibnamefont
  {Grzesiak}} \emph {et~al.},\ }\bibfield  {title} {\bibinfo {title} {Efficient
  arbitrary simultaneously entangling gates on a trapped-ion quantum
  computer},\ }\href {https://doi.org/10.1038/s41467-020-16790-9} {\bibfield
  {journal} {\bibinfo  {journal} {Nature Communications}\ }\textbf {\bibinfo
  {volume} {11}},\ \bibinfo {pages} {2963} (\bibinfo {year}
  {2020})}\BibitemShut {NoStop}%
\bibitem [{\citenamefont {Battistel}\ \emph {et~al.}(2023)\citenamefont
  {Battistel}, \citenamefont {Chamberland}, \citenamefont {Johar},
  \citenamefont {Overwater}, \citenamefont {Sebastiano}, \citenamefont
  {Skoric}, \citenamefont {Ueno},\ and\ \citenamefont {Usman}}]{battistel2023}%
  \BibitemOpen
  \bibfield  {author} {\bibinfo {author} {\bibfnamefont {F.}~\bibnamefont
  {Battistel}}, \bibinfo {author} {\bibfnamefont {C.}~\bibnamefont
  {Chamberland}}, \bibinfo {author} {\bibfnamefont {K.}~\bibnamefont {Johar}},
  \bibinfo {author} {\bibfnamefont {R.~W.~J.}\ \bibnamefont {Overwater}},
  \bibinfo {author} {\bibfnamefont {F.}~\bibnamefont {Sebastiano}}, \bibinfo
  {author} {\bibfnamefont {L.}~\bibnamefont {Skoric}}, \bibinfo {author}
  {\bibfnamefont {Y.}~\bibnamefont {Ueno}},\ and\ \bibinfo {author}
  {\bibfnamefont {M.}~\bibnamefont {Usman}},\ }\bibfield  {title} {\bibinfo
  {title} {{Real-time decoding for fault-tolerant quantum computing: progress,
  challenges and outlook}},\ }\href {https://doi.org/10.1088/2399-1984/aceba6}
  {\bibfield  {journal} {\bibinfo  {journal} {Nano Futures}\ }\textbf {\bibinfo
  {volume} {7}},\ \bibinfo {pages} {032003} (\bibinfo {year}
  {2023})}\BibitemShut {NoStop}%
\bibitem [{\citenamefont {Yang}\ \emph {et~al.}(2026)\citenamefont {Yang},
  \citenamefont {Sun}, \citenamefont {Wu}, \citenamefont {Zhang}, \citenamefont
  {Jiang}, \citenamefont {Linpeng}, \citenamefont {Zhou}, \citenamefont {Chu},
  \citenamefont {Niu}, \citenamefont {Zhong}, \citenamefont {Liu},\ and\
  \citenamefont {Yu}}]{yang2026fpga}%
  \BibitemOpen
  \bibfield  {author} {\bibinfo {author} {\bibfnamefont {X.}~\bibnamefont
  {Yang}} \emph {et~al.},\ }\href {https://arxiv.org/abs/2605.04892} {\bibinfo
  {title} {{Real-time Surface-Code Error Correction Using an FPGA-based
  Neural-Network Decoder}}} (\bibinfo {year} {2026}),\ \Eprint
  {https://arxiv.org/abs/2605.04892} {arXiv:2605.04892 [quant-ph]} \BibitemShut
  {NoStop}%
\bibitem [{\citenamefont {Hu}\ \emph {et~al.}(2026)\citenamefont {Hu},
  \citenamefont {Wang}, \citenamefont {Luo}, \citenamefont {Xiang},\ and\
  \citenamefont {Zhao}}]{hu2026}%
  \BibitemOpen
  \bibfield  {author} {\bibinfo {author} {\bibfnamefont {H.-Y.}\ \bibnamefont
  {Hu}}, \bibinfo {author} {\bibfnamefont {Z.}~\bibnamefont {Wang}}, \bibinfo
  {author} {\bibfnamefont {B.}~\bibnamefont {Luo}}, \bibinfo {author}
  {\bibfnamefont {T.}~\bibnamefont {Xiang}},\ and\ \bibinfo {author}
  {\bibfnamefont {C.}~\bibnamefont {Zhao}},\ }\href
  {https://arxiv.org/abs/2610.40490} {\bibinfo {title} {{Fast and accurate
  neural triage decoding of ultra-high-rate quantum LDPC codes}}} (\bibinfo
  {year} {2026}),\ \Eprint {https://arxiv.org/abs/2610.40490} {arXiv:2610.40490
  [quant-ph]} \BibitemShut {NoStop}%
\bibitem [{\citenamefont {{The Tesseract Decoder
  Authors}}(2026)}]{tesseractsoftware2026}%
  \BibitemOpen
  \bibfield  {author} {\bibinfo {author} {\bibnamefont {{The Tesseract Decoder
  Authors}}},\ }\href
  {https://pypi.org/project/tesseract-decoder/0.1.1.dev20260910235247/}
  {\bibinfo {title} {{tesseract-decoder}, version {0.1.1.dev20260910235247}}},\
  \bibinfo {howpublished} {{Python Package Index}} (\bibinfo {year}
  {2026})\BibitemShut {NoStop}%
\end{thebibliography}
\end{document}